# Atomic-level structure and pressure-density response of Fe-O compounds at deep Earth and exoplanetary interior conditions

Ian K. Ocampo[a,b], Donghoon Kim[c], Raymond F. Smith[b], Federica Coppari[b], Stefano Racioppi[d,f], Eva Zurek[d], J. Ryan Rygg[e], D. Alex Chin[e], Marius Millot[b], Jon H. Eggert[b], Thomas S. Duffy[a]

[a]*Department of Geosciences, Princeton University, Princeton, NJ 08544, USA*
[b]*Lawrence Livermore National Laboratory, Livermore, CA 94550, USA*
[c]*Department of Earth and Environmental Sciences, Korea University, Seoul, 02841, Korea*
[d]*Department of Chemistry, State University of New York at Buffalo, Buffalo, New York 14260-3000, USA.*
[e]*Laboratory for Laser Energetics, University of Rochester, Rochester, New York 14623, USA*
[f]*Now at Department of Materials Science and Metallurgy, University of Cambridge, Cambridge CB30FS, United Kingdom*

Corresponding author: Ian K. Ocampo (ocampo6@llnl.gov)

**Key Points:**

- Quasi-isentropically compressed $Fe_2O_3$ forms the metastable $\theta$-phase near 200 GPa before becoming disordered above ~470 GPa
- Quasi-isentropically compressed $Fe_3O_4$ adopts the $Th_3P_4$-type structure, a dense eight-fold coordinated phase stable to at least 477 GPa
- Results constrain inner core oxygen content and show iron increases the density of a key mineral in large rocky exoplanet

# Abstract

Iron oxides are planetary constituents that significantly influence the geodynamic and geochemical evolution of the deep interior of Earth and other planets. They are also potentially important for understanding the deep interiors of super-Earth and sub-Neptune exoplanets, as they are analogs to magnesium silicates in the mantles of these large bodies. Here we report the crystal structure and density of dynamically compressed oxides, $Fe_2O_3$ and $Fe_3O_4$, at multi-hundred gigapascal pressures using laser-driven ramp compression in combination with nanosecond *in situ* x-ray diffraction. We observe that hematite-type $Fe_2O_3$ adopts the $\theta$-$Fe_2O_3$ (*Aba2*) structure up to 351(12) GPa and, based on the loss of diffraction lines at higher pressure, forms a disordered structure above 468(14) GPa. For $Fe_3O_4$, we observe diffraction consistent with the crystalline $Th_3P_4$-type ($I\overline{43}d$) at 248 – 477 GPa. This result adds to the growing evidence for the importance of the $Th_3P_4$-type phase in oxides and silicates relevant to planetary interiors at ultra-high pressures. We combine our results with previous calculations for $Th_3P_4$-type $Mg_2SiO_4$ to estimate the effect of iron incorporation in the density and volume fraction of this phase in 2-5 Earth-mass exoplanets. Our results on iron oxides encompass and exceed the pressures of the Earth’s inner core, allowing us to estimate the amount of oxygen required to satisfy the inner core density deficit.

# Plain Language Summary

Iron oxides are important building blocks of rocky planets and play an important role in their chemical, thermal, and magnetic evolution, including in large rocky exoplanets whose interiors reach far more extreme pressures than Earth’s. While iron oxides are well studied at lower-mantle pressures, their response at the extreme pressure conditions expected in planetary cores and large exoplanet mantles is poorly understood. Here, we used ultra-fast compression techniques with in situ atomic-level probes to measure the structure and density of two iron oxides, hematite and magnetite, at pressures several times higher than at Earth’s center. We find that hematite adopts a metastable state before losing long-range atomic order above 468 GPa, while magnetite transforms into a dense structure in which each iron atom is surrounded by eight oxygen atoms, stable up to the highest pressures reached. Combining our densities with previous results for iron and iron-oxygen alloys, we estimate that Earth’s solid inner core could contain up to 9.9 weight percent oxygen. We further show that incorporating iron into a dense silicate phase predicted in large exoplanet mantles increases its density and the depth range over which it would be stable.

# 1. Introduction

Advances in computational and experimental methods have enabled investigation of matter under the conditions that prevail in the deep interiors of planets, including large terrestrial exoplanets for which pressures may be an order of magnitude larger than found in Earth (e.g., Duffy and Smith, 2019; Valencia et al., 2006; Wagner et al., 2012). Laser-driven dynamic compression techniques, including ramp and shock, have become important tools in studying the high-pressure response of materials in the warm dense matter regime (Falk, 2018). When combined with femtosecond to nanosecond x-ray probes, rapid laser-driven compression constrains atomic-level structure and pressure-density relationships at the extreme conditions expected to exist in planetary interiors (Wark et al., 2022). The equation of state (EOS) and atomic structure of iron oxides are of particular importance as these materials (e.g., FeO, $Fe_2O_3$, and $Fe_3O_4$) are expected to be abundant multi-valent components of rocky planet interiors and could play a fundamental role in the chemical, thermal, and dynamical evolution of the Earth and other planets. For example, the concentration and valence of iron oxides in the Earth’s mantle reflect the redox state which sets the conditions regulating chemical speciation, transport properties, and volatile outgassing (e,g., Frost and McCammon, 2008). Iron oxide enrichment may also contribute to the low-velocity anomalies observed in the lower mantle (Mao et al., 2004). Furthermore, recent work has shown that iron oxides may be stabilized at inner core pressures (Jang et al., 2023; Liu et al., 2023; Weerasinghe et al., 2015; Jiang et al., 2026). While it was previously believed that oxygen does not partition strongly into Earth’s solid inner core (Alfè et al., 2002), these recent studies show that intercalated, rather than substitutional or interstitial, oxygen can be dynamically stable, chemically favorable, and consistent with density and sound speed estimates in the inner core (Jang et al., 2023; Liu et al., 2023). Despite this fundamental importance, there remain few studies of the pressure-density response of iron oxides at pressures exceeding 100 GPa.

Under the extreme pressure-temperature (*P-T*) conditions of large terrestrial exoplanet interiors, Mg-silicates are expected to undergo a series of phase transitions to a variety of highly coordinated and dense phases (e.g., $Th_3P_4$-type $Mg_2SiO_4$, post-perovskite-$MgSiO_3$, etc.) (Murakami et al., 2004; Umemoto et al., 2017, 2006; Dutta et al. 2026). While only endmember Mg-silicates have been considered in exoplanetary interior structure models so far (Boujibar et al., 2020; Valencia et al., 2006; Van Den Berg et al., 2019), the incorporation of both ferrous ($Fe^{2+}$) and ferric ($Fe^{3+}$) iron oxides into these phases is expected to significantly affect their densities, elasticity, transport properties, as well as phase transition pressures (Hsu and Umemoto, 2022; Wan et al., 2022; Wentzcovitch et al., 2023). Iron oxides have also been shown to form a homologous, isostructural series with Mg-silicates ($(FeO)_m(Fe_2O_3)_n$–$(MgO)_{m+n}(SiO_2)_n$) and undergo a similar series of phase transitions, yet at significantly reduced pressures (<100 GPa) (Bindi et al., 2021; Bykova et al., 2016; Zurkowski et al., 2022). For example, $Fe_3O_4$ and $Fe_2O_3$ are predicted to be isostructural with $Mg_2SiO_4$ and $MgSiO_3$, respectively, at high pressures. Laser-heated diamond anvil cell (LHDAC) experiments recently revealed that $Fe_3O_4$ adopts the $Th_3P_4$-type (δ) phase ($I\overline{43}d$, 8-fold coordination) above 60 GPa and 2000 K (Khandarkhaeva et al., 2022; Zurkowski et al., 2022). Other experiments have also reported that $Fe_2O_3$ transforms to the post-perovskite structure (*Cmcm*) above ~60 GPa and temperatures exceeding 1600 K (Bykova et al., 2016; Ono and Ohishi, 2005). Figure 1 summarizes existing constraints on high-pressure phase transitions in $Fe_3O_4$ and $Fe_2O_3$. Whether further structural transformations occur in these systems above 100 GPa is presently unclear.

While dynamic compression is useful in accessing planetary interior *P-T* conditions, achieving these conditions requires tradeoffs. As the timescales of dynamic loading rival those of atomic diffusion, both strain rate and phase transition kinetics (i.e., non-equilibrium effects) may be significant in influencing structural transformations when a material is dynamically compressed across its equilibrium phase boundaries. Previous continuum-level measurements on shock-compressed $Fe_2O_3$ and $Fe_3O_4$, which show density discontinuities at ~25 and 50 GPa (Marsh, 1980; Syono et al., 1977), are insufficient to determine the structure and nature of the dynamic response of iron oxides to rapid compression. Determining whether the observed density discontinuities represent equilibrium phase transformations (Figure 1), transitions to metastable structures, electronic transitions (Kondo et al., 1980), or atomic rearrangements not previously observed or predicted requires direct, atomic-level structural analyses.

In this study, we use laser-driven ramp compression to achieve high-pressure-temperature conditions and *in situ* x-ray diffraction and velocimetry measurements to diagnose the pressure, density, and crystal structure in $Fe_3O_4$ and $Fe_2O_3$ dynamically compressed to ~500 GPa and ~700 GPa, respectively. Density functional theory calculations are performed to determine the relative phase stability. This work provides insights into the pressure, temperature, and rate-dependence of phase transitions in the iron oxide system, which are required to accurately model the interior mineralogy and dynamic structures of large, rocky planets.

## 2. Experimental Methods

### *2.1 Target configuration*

Experiments were conducted at the OMEGA-EP and OMEGA-60 laser facilities at the Laboratory for Laser Energetics, University of Rochester. $Fe_2O_3$ (5.24 $g/cm^3$) and $Fe_3O_4$ (5.17 $g/cm^3$) powders with a nominal purity of 99.995% (Alfa Aesar) were used in this study. The phases were confirmed by Raman spectroscopy. The powders were ground to ~1-2 µm average particle size, loaded into a diamond anvil cell with 800-µm culets, and cold pressed to ~2 GPa, resulting in 10-15-µm thick foils. Previous work has shown this method yields foils with ~1-3% porosity (Kim et al., 2023, 2022).

Figure 2 shows a schematic illustration of the experimental geometry. For shots aimed at below ~450 GPa, the sample foils (Fig. 2b) were adhered between a [110] single-crystal diamond (SCD) ablator (~40-µm thick) and a LiF window (~100-µm thick). A 200-nm thick Al coating was deposited on the sample side of the LiF along with an anti-reflective coating on the free surface. SCD was used as the window for experiments above 450 GPa (Fig. 2c). For these higher-stress experiments, a 1-µm gold film was deposited between two ~15-µm thick SCD plates. The gold shields the sample from radiation generated at the ablation surface and is sufficiently thin to melt and thus does not contribute to the recorded diffraction signal. The ablator-sample-window assemblies were epoxied to a 75-µm thick metal foil (Pt, Ta, or W) with a 300-μm diameter pinhole centered onto the sample pellet (Figs. 2 and S1). Additional details are given in Table 1. The target package was mounted on the front panel of a powder x-ray diffraction image plate (PXRDIP) (Rygg et al., 2012) box and secured using both 2-mm thick Ta and a 1-mm thick steel front plates for x-ray shielding from the direct beam. Each PXRDIP box was lined with five image plates that recorded the diffracted x-rays (Fig. 2).

### *2.2 X-ray Diffraction*

High-intensity ($\sim 10^{15}$ $W/cm^2$) 1-2 ns, square-top 351-nm UV laser pulses (Fig. S2 and S3) were used to irradiate thin (6-12 μm) Fe, Cu, and Ge x-ray sources (XRS) generating 6.683, 8.368, and 10.249 keV photons, respectively, for x-ray diffraction (Coppari et al., 2019). The XRS targets are positioned 17-24 mm from the target assembly at 22° and 45° from the target for OMEGA EP and OMEGA 60, respectively. Thin metal foil filters lining the PXRDIP detectors were used to attenuate higher energy peaks in the x-ray spectrum (i.e., He-$\beta$, Ly-$\alpha$, etc.). Radiation incident on the powdered sample is coherently diffracted when Bragg’s law is satisfied creating a cone of diffracted x-rays. Conical sections of the diffracted x-rays are recorded on the PXRDIP detector image plates (Fig. 2) and are subsequently converted from Cartesian coordinates to spherical coordinates. Diffraction from the edges of the uncompressed pinhole material acts as a reference for image plate calibration and coordinate conversion(Rygg et al., 2020, 2012). Pt, W, or Ta pinholes were used, and the specific material was chosen to avoid the overlap of pinhole diffraction lines with those expected for the sample. The systematic offset in the scattering angle (~1 degree $2\theta$) between the sample and the pinhole substrate is accounted for in the data analysis (Rygg et al., 2020).

### *2.3 Pressure determination*

Multi-hundred gigapascal pressure conditions were generated in the sample by irradiating the ablator with a 7-10-ns ramp-shaped laser pulse, gradually increasing in energy (Fig. S2 and S3). This drives an expanding plasma plume away from the target package, launching a series of strong stress waves into the target (Rygg et al., 2012). As the stress waves propagate through the target package, reverberations occur at the interfaces bounding the sample. These reverberations rapidly equilibrate longitudinal stress within the thin sample foil. For low-stress experiments (< 450 GPa), a line-imaging velocity interferometer system for any reflector (VISAR) (Celliers et al., 2004) monitors changes in the velocity of the sample-LiF interface (Figs. 2b and 3a). The diamond-window free-surface velocity is monitored in high-stress experiments (Figs. 2c and S4a). The line-VISAR system combines Doppler-shifted light from the moving interface or free surface with light that has been slightly delayed recording changes in velocity as interference fringes. These are projected onto a streak camera detector where changes in the fringe pattern are directly proportional to velocity (Celliers and Millot, 2023). Two VISAR channels with differing velocity sensitivities (1.6373 and 2.7361 km/s/fringe for low-stress targets; 2.7361 and 6.7601 km/s/fringe for high-stress targets) are used to unambiguously resolve the velocity history. It should be noted that we cannot rule out the presence of stress deviators due to the uniaxial-strain nature of these planar drive experiments (Fowles, 1961). We, therefore, use “pressure” to denote hydrostatic compression (simulations) and quasi-hydrostatic compression (DAC experiments) and, “stress” to refer to longitudinal stress measured by VISAR.

As the applied ramped laser pulse is tuned to extend the stress loading time and approximate an isentropic compression path, we assume that the in-material thermodynamic properties propagate as hydrodynamic characteristics and flow in the material can be described as a web of interacting characteristics (Maw, 2004; Rothman and Maw, 2006). Using the measured velocity as a boundary condition, a backward characteristics calculation is used to map the intersections of forward and backward characteristics and, with the EOS of each layer in the target package (see Supplementary Materials S2), calculate the *in situ* stress history. As there is no tabulated EOS for $Fe_3O_4$, we use zinc (Sesame #3140) to describe its mechanical response, yet we note that under these drive conditions, the calculated stress state is insensitive to the sample EOS (Rygg et al., 2020) as has been verified through hydrocode simulations. The accuracy of the method of characteristics in reverberation ramp-compression experiments using a diamond ablator and window has recently been validated using *in situ* pressure markers (Coppari et al., 2022).

Random uncertainties in the stress are calculated using Monte Carlo (MC) error propagation that randomly selects the inputs to the characteristic algorithm from a normal distribution with a specified mean and variance. We identify uncertainty in target layer thickness (1-2 µm), initial sample porosity (1-3%), VISAR phase measurements (3% of the most resolving velocity-per-fringe) (Celliers and Millot, 2023), and the x-ray probe time (50 ps) as sources of random error in our MC simulations. In each MC simulation, the median stress during the x-ray flash is computed, and the stress uncertainty is the standard deviation of the distribution of median stresses. Systematic uncertainties from the characteristics analysis, which include uncertainty in the equations of state of each layer in the target assembly and in the LiF refractive index correction (Kirsch et al., 2019), are typically 3.5%. The systematic uncertainties are not included in the stress error bar but are reported in Table S1 with the distribution of stress states during the x-ray flash.

## 3. Results

A total of fourteen experiments were performed, achieving peak pressure states in $Fe_3O_4$ from 248(7) to 477(11) GPa and in $Fe_2O_3$ from 175(6) to 721(21) GPa. Figures 3 and S4 show typical results from the characteristic analysis: 1) a Lagrangian position-time-stress map showing stress wave propagation through the sample (Fig. 3b), 2) the spatial median and standard deviation of stress as a function of time through the sample (Fig. 3c), and 3) the distribution of stress states during the x-ray flash determined from one characteristic calculation in comparison to the distribution of median stresses from the MC ensemble discussed above (Fig 3d). Figures S6 and S7 show spatially averaged stress-time profiles for all experiments.

The diffraction data were transformed into $2\theta$-$\phi$ (diffraction angle-azimuthal angle around the Debye-Scherrer ellipse) coordinates where ideal powder diffraction data are expected to project as straight lines of constant $2\theta$ indicating pressure uniformity and negligible deviatoric strain (Figure 4). All diffraction lines and high-intensity spots can be indexed as corresponding to the reference pinhole material, the polycrystalline sample foil, or the compressed diamond or LiF window. A smoothly varying two-dimensional SNIP (sensitive nonlinear iterative peaks) algorithm was used to subtract the background signal generated from Bremsstrahlung and fluorescence-induced radiation (Rygg et al., 2020). The resulting two-dimensional (2-D) diffraction images were then azimuthally averaged generating one-dimensional diffraction (1-D) patterns of intensity as a function of $2\theta$ and then converted to $d$-spacing. These 1-D diffraction patterns, or diffractograms, were used to identify candidate high-pressure crystal structures and their density. Peak positions were obtained by fitting background subtracted Gaussian line shapes to the diffraction patterns (see Table S2 and S3). Representative 2-D diffraction images and corresponding diffractograms are shown in Figure 4, with additional data in the supplemental materials (see Supplementary Materials S3 and Figures S8 and S9). The detailed results for $Fe_3O_4$ and $Fe_2O_3$ are discussed below.

### *3.1 $Fe_3O_4$*

Six experiments were performed on $Fe_3O_4$. In all but one experiment (370(15) GPa, s106952), two sample diffraction lines were observed. These were converted to interplanar *d*-spacings using Bragg’s law and the known x-ray energy (Coppari et al., 2019) to compare to likely crystal structure candidates (Table S2). As the cubic $Th_3P_4$-type ($\delta$) structure is the observed phase under static compression above ~60 GPa (Khandarkhaeva et al., 2022; Zurkowski et al., 2022), we compare our measured *d*-spacings to those expected for the $Th_3P_4$-type structure extrapolated from recent 300-K EOS data (Fig. 5a). We consistently observe two diffraction lines that can be indexed as corresponding to the (211) and (310) reflections of the $Th_3P_4$-type structure. The $Th_3P_4$-type phase is a disordered structure composed of face-sharing $FeO_8$ polyhedra with both $Fe^{2+}$ and $Fe^{3+}$ ions having partial occupancy of the same structural site (Zurkowski et al., 2022). Several other candidate post-spinel structures (i.e., $CaTi_2O_4$-type (h-$Fe_3O_4$), $Yb_3S_4$-type ($\gamma$-$Fe_3O_4$), $P2_1/c$, and $Pca2_1$) and iron oxide breakdown products (i.e., FeO, $Fe_4O_5$, $Fe_5O_7$, and $Fe_{25}O_{32}$), which have been observed under static loading (Bykova et al., 2016; Fischer et al., 2011; Khandarkhaeva et al., 2022; Zurkowski et al., 2022) or were computationally predicted (Weerasinghe et al., 2015) were also compared to our experimentally observed *d*-spacings. However, these were not consistent with the data (Fig. S10). In experiment s106952 (370 GPa), we observe only one sample diffraction line (002 reflection), but note that the expected projection of the (310) sample peak would overlap with the (002) reflection of the Ta pinhole.

Figures 5a shows the *d*-spacings observed in this study as a function of pressure. Densities (weighted by uncertainty in the sample peak position) assuming the $Th_3P_4$ structure, are reported in Table 1 and shown in comparison to extrapolations of the 300-K EOS of the $Th_3P_4$-type structure and the continuum-level densities determined from shock compression experiments (Marsh, 1980; Zurkowski et al., 2022) in Fig. 5b. Note that we cannot distinguish between the $Th_3P_4$-type structure ($I\bar{4}3d$) and its ordered modification ($I\bar{4}2d$) due to limitations in instrument resolution (~1° 2$\theta$).

### *3.2 $Fe_2O_3$*

Eight experiments were performed on $Fe_2O_3$ samples. At pressures up to 351(12) GPa, 2-5 sample diffraction lines were observed. For experiment s34585 [175(6) GPa, Fig. S9a and S9b, lower panel], one 2-ns OMEGA EP beam was used to irradiate a Fe XRS, and two low-intensity, low-scattering angle (high *d*-spacing) peaks were observed. A third sample peak was overlapped with the reference Pt (111) reflection at a scattering angle of ~49.1°. We estimate the position of the sample line to be 2.231 Å by fitting this asymmetric peak using two Gaussian profiles. Note that limitations in the SNIP algorithm may introduce additional uncertainty in the position of this peak. A fourth, highly textured peak is observed at ~71.1° (1.599 Å). As the peak’s position is inconsistent with both the diamond ablator and LiF window compressed to this stress, this feature is interpreted as a sample diffraction line. For all experiments above 175 GPa, at least two lasers (2050 J/beam for OMEGA EP and 28 beams at 400 J/beam for OMEGA 60 experiments) were used to generate x-rays increasing the observed diffraction intensity in experiments s35007 and s35016. Furthermore, a Ta, rather than Pt, reference foil was used to reduce the overlap between diffraction lines from the pinhole and the sample. As a result of the increased photon flux and optimized pinhole material, at 211(6) GPa, we observed five sample diffraction lines including two at low scattering angles (corresponding to *d*-spacings of 2.801 and 3.143 Å) as well as at ~49.9° (2.197 Å). These are consistent with the peak positions observed at 175(6) GPa, considering the effects of increased pressure. Upon further compression to 256(5) and 264(7) GPa, we only observe two sample diffraction lines at ~2.73 and ~2.15 Å. Finally, at 351 GPa, we observe four diffraction lines at similar positions as experiments from 175 to 264 GPa – defining a consistent trend in compression – indicating the likely synthesis of the same structure. The fitted sample peak *d*-spacings from all experiments are shown in Table S3.

To investigate possible structures, we consider both the post-perovskite (referred to as the $\eta$-phase) and the presumed metastable $\theta$-$Fe_2O_3$ phase (Bykova et al., 2016). Upon laser heating between 1000 and 1500 K at 80 GPa, Bykova et al. (2016) observed only the $\theta$-$Fe_2O_3$ phase (*Aba2*), yet heating to 1600 K resulted in the formation of the $\eta$-phase (*Cmcm*, post perovskite). We compare our experimentally observed *d*-spacings to the expected *d*-spacings for both the $\eta$- and $\theta$-$Fe_2O_3$ phases calculated from their room-temperature isotherm (Bykova et al., 2016). We also compared our results to the low-spin $Rh_2O_3$-II-type (static experiment) (Bykova et al., 2016) as well as the computationally predicted $Pmc2_1$ (non-magnetic $Rh_2O_3$-II-type), *Cmca* (see Section S5), and $P2_12_12_1$ structures (Ghosh and de Gironcoli, 2009; Weerasinghe et al., 2015). The presence and position of the high *d*-spacing peaks (Fig. 6 and S9 inset) preclude the *Cmca* and $Pmc2_1$ structures as well as breakdown products (discussed in *Section 3.2*) (Fig. S11). Furthermore, unit cell parameters fitted assuming the $Rh_2O_3$-II-type structure result in densities greater than the extrapolated 300-K curve for this phase. Our *d*-spacings are most consistent with those of the $\theta$-$Fe_2O_3$ phase (Figs. 6 and S11). The orthorhombic $\theta$-$Fe_2O_3$ phase, which has been proposed to be a structure with Fe in the low-spin state (Bykova et al., 2016), is composed of highly distorted, corner and face-sharing $FeO_6$ trigonal prisms with a single cation site. We calculated densities using the (211) and (111) reflections of the $\theta$-phase, which are consistently observed up to 351 GPa, and assuming fixed lattice parameter ratios from (Bykova et al., 2016).

Above 351 GPa, we performed three experiments at 468(14), 557(16), and 721(21) GPa. At 468 and 557 GPa, no sharp diffraction peaks were observed, but a broad feature was identified at ~51.9° (~2.12 Å) (S9c and S9d), qualitatively similar in position to the first sharp diffraction peak reported for shock-compressed $Fe_2O_3$ melt at ~400 GPa (Crépisson et al., 2026). At 721 GPa, a diffuse diffraction peak cannot be unambiguously identified likely due to the increased background associated with higher laser ablation pressure. We interpret the loss of sharp diffraction peaks as indicative of a change to a disordered structure (i.e., amorphous, fluid, nanocrystalline). Due to a lack of direct temperature constraints and diagnostic limitations (e.g., inability to measure shear modulus) we cannot distinguish between fluids and amorphous solids. Hence, we conclude that $Fe_2O_3$ undergoes two structural transformations under laser-driven ramp compression: 1) from the ambient pressure $\alpha$ phase to the high-pressure $\theta$-phase below 175 GPa and 2) from the $\theta$-phase to a highly disordered structure between 351 and 468 GPa.

### *3.3 Assessment of metastability of the $\theta$-$Fe_2O_3$ phase*

The relative stabilities of the $\alpha$-, $\eta$-, and $\theta$-phases of $Fe_2O_3$ were calculated at the PBE+U level of theory in the pressure range between 0-150 GPa at zero temperature (See supplementary materials section S5 and Figure S13). At 50 GPa, the $\eta$- and $\theta$-phase are predicted to be more stable than the $\alpha$-phase. At this pressure at 0 K, the $\eta$-phase is the most stable polymorph, in line with the static high-pressure observations (Bykova et al., 2016) and previous calculations (Greenberg et al., 2018; Leonov et al., 2019). The $\theta$-phase is metastable by ~200 meV/atom compared to the $\eta$-phase. However, the $\theta$-phase was experimentally observed between 67 and 115 GPa and in the temperature range of ~300 – 1600 K, and thus entropy contributions promoted by temperature or non-local correlation effects (Leonov et al., 2019) might be important in determining the stability order of the $Fe_2O_3$ phases. The shear stresses associated with uniaxial loading may further contribute to the formation of the $\theta$-phase in our experiments.

Density functional theory calculations were also performed to study the behavior of $Fe_2O_3$ at higher pressure. At 200 GPa, it was not possible to optimize the geometry of the $\theta$-phase using the methodology described in Section S5 because this polymorph would undergo a virtually barrierless transformation into a new phase. Provided that finite temperature effects do not influence the stability order, these calculations suggest that the $\theta$-$Fe_2O_3$ phase is metastably synthesized in our experiments and transformation to structures with a lower enthalpy (i.e., $\eta$-$Fe_2O_3$ or the *Cmca* structure) is likely inhibited by phase transformation kinetics.

## 4. Discussion

### *4.1 Phase transitions and kinetics under dynamic compression*

Static structural measurements by X-ray diffraction extend to 110 GPa for $Fe_2O_3$ (Bykova et al., 2016) and 115 GPa for $Fe_3O_4$ (Zurkowski et al., 2022). Gas-gun shock wave studies have also been reported to ~140 GPa for these materials (Marsh, 1980) but provide no atomic-level structural information. Recently, laser shock experiments have reported Hugoniot states for $Fe_2O_3$ up to 700 GPa (Amouretti et al., 2024) and x-ray diffraction experiments were carried out up to ~400 GPa (Amouretti et al., 2025; Crépisson et al., 2025, 2026). The work reported here provides the first measurements for these materials along a ramp compression path and greatly extends x-ray diffraction characterization to 477 GPa for $Fe_3O_4$ and 721 GPa for $Fe_2O_3$. Notably, the $\theta$-$Fe_2O_3$ phase observed here has not been reported in these shock-compression studies, which instead observe a transition directly from the $\alpha$ (or $\alpha'$) phase to a disordered or molten state (Amouretti et al., 2025; Crépisson et al., 2025). This discrepancy may primarily reflect the substantially higher temperatures generated along the shock Hugoniot relative to the quasi-isentropic ramp-compression path used here, which could suppress or bypass the $\theta$-phase stability field; differences in initial sample texture or porosity between the studies may also be a contributing factor.

Our results show that fast ramp compression can produce the same structures, including both stable and metastable phases, as are observed under static compression, but extending to higher pressures. Under nanosecond ramp compression, we observe that $Fe_3O_4$ transforms to the high-pressure $Th_3P_4$-type structure, involving a 4/6- to 8-fold increase in cation coordination. Conversely, $Fe_2O_3$ undergoes two metastable phase transformations – to the $\theta$-phase above 175 GPa and a disordered phase between 351 GPa and 468 GPa – rather than transforming to the stable post-perovskite ($\eta$) phase. Whereas it has been suggested that the transformation from a spinel-type structure to the $Th_3P_4$-type structure could proceed via the diffusionless fcc-bcc Bain transformation path where cations undergo a minor distortion shuffle (Goswami, 2012), the transformation from the corundum-type ($\alpha$) $Fe_2O_3$ to the high-pressure $\eta$ phase proceeds via the $\theta$ phase and further requires substantial heating (>1800 K) to be completed (Bykova et al., 2016). This suggests that the transition to the $\eta$ phase is sluggish and may not occur under the nanosecond timescales of laser-driven ramp compression. Experiments at intermediate compression rates, using a dynamic diamond anvil cell, for example, may provide further insights into the formation of metastable phases as a function of compression rate and pressure/stress.

Recent laser shock compression experiments on $Fe_2O_3$ report evidence for amorphization at 122 GPa (Crépisson et al., 2025). Similar behavior is observed in enstatite ($MgSiO_3$) where, under laser-driven shock compression, pressure-induced disordering was observed instead of formation of the perovskite and post-perovskite polymorphs (Hernandez et al., 2020) on nanosecond timescales. In contrast, our work shows that laser-based ramp compression provides a means to extend examination of crystal structures and phase transitions well beyond the limits of conventional static compression experiments while avoiding the amorphization and melting that commonly occurs under shock compression at relatively modest pressures.

Diffraction measurements at multi-hundred GPa using nanosecond x-ray pulses under ramp compression are nevertheless very challenging due to the short time duration and strong plasma-produced x-ray background (Rygg et al., 2012). Hence sometimes diffraction peaks are not observed under ramp compression for a given sample, but the cause of this is often unclear as to whether the material has become disordered, or the signal-to-noise is too low to detect the crystalline peaks. This is a particular problem for geological materials which may have complex structures and low atomic number constituents. Our results on $Fe_2O_3$ are thus of interest in that they show progressive weakening and broadening of diffraction peaks followed by their disappearance, providing more direct evidence for the occurrence of crystalline-to-disordered transformations under ramp compression than available so far. Note that, while uncertain, available constraints on temperature suggest that ramp compression produces conditions that are below the melting line for oxide materials studies so far.

## *4.2 Implications for Earth’s inner-core composition*

The crystallization of the Earth’s inner core plays a critical role in the generation and persistence of the Earth’s magnetic field (Lister and Buffett, 1995). Due to its propensity for partitioning into liquid iron during planetary accretion and core segregation, oxygen has been proposed as a primary light element of the Earth’s liquid outer core (Fischer et al., 2015; Siebert et al., 2013) but previous studies suggested that oxygen was largely excluded from the solid inner core during its crystallization (Alfè et al., 2007; Hirose et al., 2021). This latter view has been challenged by recent computational results at inner core pressures and experimental work up to 245 GPa that have shown that closed-packed iron layers may incorporate oxygen-only intercalated layers forming $Fe_nO$ (n=2-9) compounds (Liu et al., 2023; Jiang et al., 2026). These novel iron oxides exhibit densities and sound velocities (Jang et al., 2023) consistent with Earth model PREM (Dziewonski and Anderson, 1981) and elastic anisotropies (Liu et al., 2023) qualitatively consistent inner core seismic anisotropy (Song, 1997). To provide experimental constraints directly at inner core pressures on the amount of oxygen required to satisfy the inner core density deficit (Hirose et al., 2021), we combine our density measurements for $Fe_3O_4$ and $Fe_2O_3$ with those from previous measurements on Fe (Smith et al., 2018) and $Fe_{0.94}O$ (Coppari et al., 2021) under dynamic ramp compression. We use an additive equation of state approach (Altschuler and Sharipdzhanov, 1971; McQueen, 1989), where the density of a mixture can be characterized by the mass-weighted averages of the endmember compositions. Previous works have used this linear mixing method to determine the density of Fe-FeX (X = O, Si, S, C) compounds (Badro et al., 2007), yet due to limited pressure coverage, large extrapolations from <100 GPa to inner core pressures were required. Furthermore, these studies often only consider the $Fe\text{-}FeX_Y$ (Y = 1) system, but in the case of iron oxides, we can use the densities of $Fe_3O_4$ and $Fe_2O_3$ as well as $Fe_{1-x}O$ to provide a more robust compositional model, which incorporates the effects of iron valence, electronic state, and differing crystal structures. We find that linear mixing is insufficient to accurately describe the density of all iron oxides and thus fit our data to a second-order polynomial (Figure S12). We perform this fit in 1 GPa intervals from 328 to 364 GPa and interpolate the results at each pressure to determine the oxygen mass fraction that best matches PREM. Assuming oxygen as its only light element, we find that an inner core containing 9.9 wt% O ($Fe_{2.6}O$) can account for the density deficit of the inner core relative to pure iron (Figure 7). We note that temperatures are not directly measured in ramp compression experiments, yet previous works have estimated temperatures of ~2000-3000 K using similar target designs and pulse shapes (Fratanduono et al., 2021; Kim et al., 2022). This, therefore, represents an upper bound on the oxygen content of the inner core as densities along the inner core adiabat (~6000 K) will be lower than those measured in our experiments due to thermal expansivity. This highlights the importance of development of *in situ* temperature probes such as Extended X-ray Absorption Fine Structure (EXAFS), Debye-Waller factor, pyrometry, and thermal diffuse scattering methods during ramp compression to more accurately develop thermal equations of state for important planetary materials.

### *4.3 Implications for exoplanet interiors*

Recent computational work has proposed the existence of highly coordinated, dense Mg-silicates under conditions of the deep interiors of large, rocky exoplanets (Umemoto et al., 2017). The effect of these phases on the density, thermal, and viscosity structure of super-Earth to sub-Neptune-sized planets has begun to be explored (Boujibar et al., 2020; Van Den Berg et al., 2019), yet the incorporation of iron into these models has largely been neglected. For a crystalline structure with just a single symmetrically distinct cation site, as in the case of the disordered $Th_3P_4$-type phase (Umemoto et al., 2017; Zurkowski et al., 2022), a solid solution between iron oxides and Mg-silicates may be enhanced. The present results provide the first evidence for formation of the $Th_3P_4$ phase in Fe-bearing phases directly at deep exoplanetary conditions, as previous work was limited to low pressures (Zurkowski et al., 2026) or performed on Mg-endmember silicates (Dutta et al., 2026) and analogs (Dutta et al., 2022). The stability of the $Th_3P_4$-type phase for a mixed-valence Fe-rich composition across a wide pressure range provides experimental support for the potential relevance of this structure across compositions in the $Fe_3O_4$-$Mg_2SiO_4$ system and supports its likely stability for exoplanet mantle compositions.

To provide an initial estimate of the effect of iron incorporation into this phase, we calculated the densities and transition pressures of $Fe_3O_4$-$Mg_2SiO_4$ mixtures (weighted by mass fraction) at pressures relevant to the core-mantle boundaries of 2-5 Earth-mass rocky exoplanets (Figure S14a). Densities for the $Mg_2SiO_4$ endmember are from (Umemoto et al., 2017) at 4000 K and the transition pressures to the $Th_3P_4$ phase are taken as 70 and 480 GPa for $Fe_3O_4$ and $Mg_2SiO_4$, respectively (Umemoto et al., 2017; Zurkowski et al., 2022). A Mie-Gruneisen-Debye model is used to estimate the 4000-K isotherm of $Fe_3O_4$ ((Jackson and Rigden, 1996; Siersch et al., 2023), see also Supplementary Materials S6). Based on this simple model, a mantle bulk composition of $(Mg_{0.9}, Fe^{2+}_{0.05}, Fe^{3+}_{0.05})_2(Si_{0.9}, Fe^{3+}_{0.1})O_4$ (corresponding to $9Mg_2SiO_4 + 1Fe_3O_4$) has ~8% higher density than the Mg-endmember at 500 GPa. Furthermore, the predicted decrease in the transition pressure due to iron incorporation would result in a significant increase in the volume fraction of the $Th_3P_4$-type phase in the deep interiors of large, rocky exoplanets greater than 3 Earth masses (Figure S14b). We note that this mass-fraction mixing approach does not distinguish between the two substitution mechanisms required to convert $Fe_3O_4$ to $Mg_2SiO_4$: the isovalent substitution of $Fe^{2+}$ by $Mg^{2+}$, and the coupled, heterovalent substitution of $2Fe^{3+}$ by $Mg^{2+} + Si^{4+}$. Recent experiments on $MgFe_2O_4$, in which $Mg^{2+}$ fully replaces $Fe^{2+}$ while $Fe^{3+}$ is retained, show that this isovalent substitution alone has little effect on the $Th_3P_4$ transition pressure relative to $Fe_3O_4$, suggesting that the coupled $Fe^{3+} \leftrightarrow (Mg^{2+},Si^{4+})$ substitution may be responsible for the ~400 GPa difference between the two endmembers (Zurkowski et al., 2026). Our linear mixing estimate should therefore be treated as a first-order approximation and compositions in which iron is concentrated on the Si-site may show a steeper transition-pressure dependence than predicted here.

Iron incorporation can have important effects on many properties of a phase including its melting behavior, rheology, and electrical and thermal conductivity, all of which can affect the structure and dynamical behavior of a planet. The spin state of iron is necessary to characterize, as well as the partitioning of iron between the $Th_3P_4$-type phase and other oxides (e.g. B1 or B2 phases of (Mg,Fe)O ferropericlase (Auzende et al., 2008; Hsu and Umemoto, 2022)) or silicates (e.g., $MgSi_2O_5$ $P2_1/c$ phase (Umemoto et al., 2017)). Recent first-principles calculations predict that $Fe^{2+}$ favors an intermediate-spin state in $Th_3P_4$-type $Mg_2SiO_4$ across 400 GPa–1 TPa (Wan et al., 2025), though this study considers only $Fe^{2+}$ substitution and does not address the spin state of $Fe^{3+}$, which enters this phase through the coupled substitution discussed above. While further confirmation is required on compositions with iron contents in the range expected for these exoplanets, our results highlight the potential importance of iron content on key properties of the $Th_3P_4$-type phase of $Mg_2SiO_4$ and on the overall mineralogy and dynamics of the deep interior of terrestrial-type exoplanets.

# 5. Conclusion

Iron oxides play a fundamental role in shaping the dynamics of planetary interiors and influencing the mineralogical compositions of Earth and rocky-type exoplanets. To probe the response of these materials at the pressure-temperature conditions expected to exist in deep planetary interiors, we performed laser-driven ramp compression with *in situ* x-ray diffraction on $Fe_2O_3$ and $Fe_3O_4$. On the nanosecond time scales of our experiments, we observe that hematite-type $Fe_2O_3$ transforms to the metastable θ-phase below 175 GPa and finally to a disordered structure above 351 GPa. In contrast, we observe diffraction consistent with the crystalline $Th_3P_4$-type $Fe_3O_4$ above ~250 GPa and up to the highest achieved stress (~477 GPa). These findings highlight the complexity of iron oxide behavior under extreme pressure-temperature conditions and emphasize the need to explore not only the pressure and temperature dependence of phase transformations but also the rate dependence. The pressures achieved in this study extend the experimental pressure range covered in these materials by more than a factor of 4, directly reaching pressures of and beyond the Earth’s inner core and to the deep mantle of large rocky exoplanets. We show that *in situ* x-ray diffraction can be a fundamental tool to identify lower symmetry and amorphous materials at multi-megabar pressures. Using our stress-density results, we develop a simple compositional model for the $FeO_x$ (x = 0-1.5) system and show that an inner core composition of Fe9.9wt%O can satisfy the density deficit of the inner core, although *in situ* temperature measurements are required to better constrain our mixing model. Finally, we show that incorporation of iron into $Th_3P_4$-type $Mg_2SiO_4$ will increase both the density and likely the volume fraction of that phase in the deep interiors of large, rocky exoplanets.

## Acknowledgements

We gratefully acknowledge Carol Davis (LLNL), John Copley, Sirus Han, and the Laboratory for Laser Energetics staff for their invaluable help with shot day planning and expert experimental assistance. This material is based upon work supported by the Department of Energy [National Nuclear Security Administration] University of Rochester “National Inertial Confinement Fusion Program” under Award Number DE-NA0004144. The research and materials incorporated in this work were partially developed at the National Laser Users’ Facility at the University of Rochester’s Laboratory for Laser Energetics, with financial support from the U.S. Department of Energy under Cooperative Agreement DE-NA0001944. Partial funding for this research was provided by the Center for Matter at Atomic Pressures (CMAP), a National Science Foundation (NSF) Physics Frontier Center, under Award PHY-2020249. Lawrence Livermore National Laboratory's AnalyzeVISAR and AnalyzePXRDIP codes were used for data analysis. Portions of the work were performed under the auspices *of the* U.S. *Department of Energy by* Lawrence *Livermore* National Laboratory under contract DE-AC52-07NA27344. DFT computations were carried out at the Center for Computational Research (CCR) at the University at Buffalo (http://hdl.handle.net/10477/79221). During preparation of this manuscript, the authors used Claude Sonnet 5 to assist with editing for clarity. All suggested edits were reviewed and revised as necessary by the authors.

## Data Availability Statement

All VISAR, x-ray diffraction, and x-ray source data are available in the Mendeley Data Repository in Ocampo et al., (2026) (doi: 10.17632/xjs3f4pbs2.1).

## Conflict of Interest Disclosure

The authors declare there are no conflicts of interest for this manuscript.

# 6. References

Alfè, D., Gillan, M.J., Price, G.D., 2007. Temperature and composition of the Earth’s core. Contemporary Physics 48, 63–80. https://doi.org/10.1080/00107510701529653

Alfè, D., Gillan, M.J., Price, G.D., 2002. Ab initio chemical potentials of solid and liquid solutions and the chemistry of the Earth’s core. The Journal of Chemical Physics 116, 7127–7136. https://doi.org/10.1063/1.1464121

Altschuler, L., Sharipdzhanov, I., 1971. Additive equation of state of silicates at high pressure. Physics of Solid Earth 3, 167.

Amouretti, A., Crépisson, C., Azadi, S., Brisset, F., Cabaret, D., Campbell, T., Chin, D.A., Collins, G.W., Hansen, L., Fiquet, G., Forte, A., Gawne, T., Guyot, F., Heighway, P., Heriprë, E., Cunningham, E., Lee, H.J., McGonegle, D., Nagler, B., Pintor, J., Polsin, D.N., Rousse, G., Shi, Y., Smith, E., Wark, J.S., Vinko, S.M., Harmand, M., 2025. Isostructural Phase Transition of $Fe_2O_3$ under Laser Shock Compression. Phys. Rev. Lett. 134, 176102. https://doi.org/10.1103/PhysRevLett.134.176102

Amouretti, A., Harmand, M., Albertazzi, B., Boury, A., Benuzzi-Mounaix, A., Chin, D.A., Guyot, F., Koenig, M., Vinci, T., Fiquet, G., 2024. Laser-driven shock compression and equation of state of $Fe_2O_3$ up to 700 GPa. Phys. Rev. B 110, 144110. https://doi.org/10.1103/PhysRevB.110.144110

Auzende, A.-L., Badro, J., Ryerson, F.J., Weber, P.K., Fallon, S.J., Addad, A., Siebert, J., Fiquet, G., 2008. Element partitioning between magnesium silicate perovskite and ferropericlase: New insights into bulk lower-mantle geochemistry. Earth and Planetary Science Letters 269, 164–174. https://doi.org/10.1016/j.epsl.2008.02.001

Badro, J., Fiquet, G., Guyot, F., Gregoryanz, E., Occelli, F., Antonangeli, D., d’Astuto, M., 2007. Effect of light elements on the sound velocities in solid iron: Implications for the composition of Earth’s core. Earth and Planetary Science Letters 254, 233–238. https://doi.org/10.1016/j.epsl.2006.11.025

Bindi, L., Sinmyo, R., Bykova, E., Ovsyannikov, S.V., McCammon, C., Kupenko, I., Ismailova, L., Dubrovinsky, L., Xie, X., 2021. Discovery of Elgoresyite, $(Mg,Fe)_5Si_2O_9$: Implications for Novel Iron-Magnesium Silicates in Rocky Planetary Interiors. ACS Earth Space Chem. 5, 2124–2130. https://doi.org/10.1021/acsearthspacechem.1c00157

Blöchl, P.E., 1994. Projector augmented-wave method. Physical Review B - Condensed Matter and Materials Physics 50, 17953–17979. https://doi.org/10.1103/PhysRevB.50.17953

Boehly, T.R., Brown, D.L., Craxton, R.S., Keck, R.L., Knauer, J.P., Kelly, J.H., Kessler, T.J., Kumpan, S.A., Loucks, S.J., Letzring, S.A., Marshall, F.J., McCrory, R.L., Morse, S.F.B., Seka, W., Soures, J.M., Verdon, C.P., 1997. Initial performance results of the OMEGA laser system. Optics Communications 133, 495–506. https://doi.org/10.1016/S0030-4018(96)00325-2

Boujibar, A., Driscoll, P., Fei, Y., 2020. Super-Earth Internal Structures and Initial Thermal States. J. Geophys. Res. Planets 125. https://doi.org/10.1029/2019JE006124

Bradley, D.K., Eggert, J.H., Smith, R.F., Prisbrey, S.T., Hicks, D.G., Braun, D.G., Biener, J., Hamza, A.V., Rudd, R.E., Collins, G.W., 2009. Diamond at 800 GPa. Phys. Rev. Lett. 102, 075503. https://doi.org/10.1103/PhysRevLett.102.075503

Bykova, E., Dubrovinsky, L., Dubrovinskaia, N., Bykov, M., McCammon, C., Ovsyannikov, S.V., Liermann, H.-P., Kupenko, I., Chumakov, A.I., Rüffer, R., Hanfland, M., Prakapenka, V., 2016. Structural complexity of simple $Fe_2O_3$ at high pressures and temperatures. Nat Commun 7, 10661. https://doi.org/10.1038/ncomms10661

Celliers, P.M., Bradley, D.K., Collins, G.W., Hicks, D.G., Boehly, T.R., Armstrong, W.J., 2004. Line-imaging velocimeter for shock diagnostics at the OMEGA laser facility. Review of Scientific Instruments 75, 4916–4929. https://doi.org/10.1063/1.1807008

Celliers, P.M., Millot, M., 2023. Imaging velocity interferometer system for any reflector (VISAR) diagnostics for high energy density sciences. Review of Scientific Instruments 94, 011101. https://doi.org/10.1063/5.0123439

Cococcioni, M., De Gironcoli, S., 2005. Linear response approach to the calculation of the effective interaction parameters in the LDA+U method. Physical Review B - Condensed Matter and Materials Physics 71, 035105. https://doi.org/10.1103/PhysRevB.71.035105

Coppari, F., Fratanduono, D.E., Millot, M., Kraus, R.G., Lazicki, A., Rygg, J.R., Smith, R.F., Eggert, J.H., 2022. X-ray diffraction measurements and pressure determination in nanosecond compression of solids up to 600 GPa. Phys. Rev. B 106, 134105. https://doi.org/10.1103/PhysRevB.106.134105

Coppari, F., Smith, R.F., Thorn, D.B., Rygg, J.R., Liedahl, D.A., Kraus, R.G., Lazicki, A., Millot, M., Eggert, J.H., 2019. Optimized x-ray sources for x-ray diffraction measurements at the Omega Laser Facility. Review of Scientific Instruments 90, 125113. https://doi.org/10.1063/1.5111878

Coppari, F., Smith, R.F., Eggert, J.H., Wang, J., Rygg, J.R., Lazicki, A., Hawreliak, J.A., Collins, G.W., Duffy, T.S., 2013. Experimental evidence for a phase transition in magnesium oxide at exoplanet pressures. Nature Geosci 6, 926–929. https://doi.org/10.1038/ngeo1948

Coppari, F., Smith, R.F., Wang, J., Millot, M., Kim, D., Rygg, J.R., Hamel, S., Eggert, J.H., Duffy, T.S., 2021. Implications of the iron oxide phase transition on the interiors of rocky exoplanets. Nat. Geosci. 14, 121–126. https://doi.org/10.1038/s41561-020-00684-y

Crépisson, C., Amouretti, A., Harmand, M., Sanloup, C., Heighway, P., Azadi, S., McGonegle, D., Campbell, T., Pintor, J., Chin, D.A., Smith, E., Hansen, L., Forte, A., Gawne, T., Lee, H.J., Nagler, B., Shi, Y., Fiquet, G., Guyot, F., Makita, M., Benuzzi-Mounaix, A., Vinci, T., Miyanishi, K., Ozaki, N., Pikuz, T., Nakamura, H., Sueda, K., Yabuuchi, T., Yabashi, M., Wark, J.S., Polsin, D.N., Vinko, S.M., 2025. Shock-driven amorphization and melting in $Fe_2O_3$. Phys. Rev. B 111, 024209. https://doi.org/10.1103/PhysRevB.111.024209

Crépisson, C., Fitzgerald, M., Peake, D., Heighway, P.G., Stevens, T., Descamps, A., McGonegle, D., Amouretti, A., Alaa El-Din, K.K., Andrzejewski, M., Azadi, S., Brambrink, E., Camarda, C., Chin, D.A., Di Dio Cafiso, S., Coutinho Dutra, A., Höppner, H., Yamamoto, K., Karamched, P.S., Konôpková, Z., Nakatsutsumi, M., Ozaki, N., Polsin, D.N., Schwinkendorf, J.-P., Shoulga, G., Strohm, C., Tang, M., Taylor, H., Toncian, M., Wang, Y., Yao, J., Gregori, G., Wark, J.S., Appel, K., Harmand, M., Vinko, S.M., 2026. Structural evolution of iron oxides melts at Earth’s outer-core pressures. Nat Commun 17, 8527. https://doi.org/10.1038/s41467-026-75204-4

Davis, J.-P., Knudson, M.D., Shulenburger, L., Crockett, S.D., 2016. Mechanical and optical response of [100] lithium fluoride to multi-megabar dynamic pressures. J. Appl. Phys. 120, 165901. https://doi.org/10.1063/1.4965869

Duffy, T.S., Smith, R.F., 2019. Ultra-High Pressure Dynamic Compression of Geological Materials. Front. Earth Sci. 7, 23. https://doi.org/10.3389/feart.2019.00023

Dutta, R., Tracy, S.J., Cohen, R.E., Miozzi, F., Luo, K., Yang, J., Burnley, P.C., Smith, D., Meng, Y., Chariton, S., Prakapenka, V.B., Duffy, T.S., 2022. Ultrahigh-pressure disordered eight-coordinated phase of $Mg_2GeO_4$: Analogue for super-Earth mantles. Proc. Natl. Acad. Sci. U.S.A. 119, e2114424119. https://doi.org/10.1073/pnas.2114424119

Dutta, R., Lazicki, A.E., Han, S., Ocampo, I.K., Smith, R.F., Gorman, M.G., Singh, S., Racioppi, S., Koizumi, S., Hamel, S., Braun, D., Das, P., Zurek, E., Krygier, A., Eggert, J.H., Duffy, T.S., 2026. Synthesis of a novel eight-coordinated phase of $Mg_2SiO_4$ at pressures of deep exoplanetary interiors. Nat Commun, in press.

Dziewonski, A.M., Anderson, D.L., 1981. Preliminary reference Earth model. Physics of the Earth and Planetary Interiors 25, 297–356. https://doi.org/10.1016/0031-9201(81)90046-7

Falk, K., 2018. Experimental methods for warm dense matter research. High Pow Laser Sci Eng 6, e59. https://doi.org/10.1017/hpl.2018.53

Fei, Y., Frost, D.J., Mao, H.-K., Prewitt, C.T., Haeusermann, D., 1999. In situ structure determination of the high-pressure phase of $Fe_3O_4$. American Mineralogist 84, 203–206. https://doi.org/10.2138/am-1999-1-222

Fischer, R.A., Campbell, A.J., Shofner, G.A., Lord, O.T., Dera, P., Prakapenka, V.B., 2011. Equation of state and phase diagram of FeO. Earth and Planetary Science Letters 304, 496–502. https://doi.org/10.1016/j.epsl.2011.02.025

Fischer, R.A., Nakajima, Y., Campbell, A.J., Frost, D.J., Harries, D., Langenhorst, F., Miyajima, N., Pollok, K., Rubie, D.C., 2015. High pressure metal–silicate partitioning of Ni, Co, V, Cr, Si, and O. Geochimica et Cosmochimica Acta 167, 177–194. https://doi.org/10.1016/j.gca.2015.06.026

Fowles, G.R., 1961. Shock Wave Compression of Hardened and Annealed 2024 Aluminum. Journal of Applied Physics 32, 1475–1487. https://doi.org/10.1063/1.1728382

Fratanduono, D.E., Millot, M., Braun, D.G., Ali, S.J., Fernandez-Pañella, A., Seagle, C.T., Davis, J.-P., Brown, J.L., Akahama, Y., Kraus, R.G., Marshall, M.C., Smith, R.F., O’Bannon, E.F., McNaney, J.M., Eggert, J.H., 2021. Establishing gold and platinum standards to 1 terapascal using shockless compression. Science 372, 1063–1068. https://doi.org/10.1126/science.abh0364

Frost, D.J., McCammon, C.A., 2008. The Redox State of Earth’s Mantle. Annu. Rev. Earth Planet. Sci. 36, 389–420. https://doi.org/10.1146/annurev.earth.36.031207.124322

Ghosh, D.B., de Gironcoli, S., 2009. Structural and spin transitions in $Fe_2O_3$. https://doi.org/10.48550/ARXIV.0903.2104

Goswami, A., 2012. A Diffusionless Transformation Path Relating $Th_3P_4$ and Spinel Structure: Opportunities to Synthesize Ceramic Materials at High Pressures. arXiv:1204.4825 [cond-mat.mtrl-sci]. https://doi.org/10.48550/ARXIV.1204.4825

Greenberg, E., Leonov, I., Layek, S., Konopkova, Z., Pasternak, M.P., Dubrovinsky, L., Jeanloz, R., Abrikosov, I.A., Rozenberg, G.Kh., 2018. Pressure-Induced Site-Selective Mott Insulator-Metal Transition in $Fe_2O_3$. Phys. Rev. X 8, 031059. https://doi.org/10.1103/PhysRevX.8.031059

Hernandez, J. -A., Morard, G., Guarguaglini, M., Alonso-Mori, R., Benuzzi-Mounaix, A., Bolis, R., Fiquet, G., Galtier, E., Gleason, A.E., Glenzer, S., Guyot, F., Ko, B., Lee, H.J., Mao,

W.L., Nagler, B., Ozaki, N., Schuster, A.K., Shim, S.H., Vinci, T., Ravasio, A., 2020. Direct Observation of Shock-Induced Disordering of Enstatite Below the Melting Temperature. Geophysical Research Letters 47, e2020GL088887. https://doi.org/10.1029/2020GL088887

Hirose, K., Wood, B., Vočadlo, L., 2021. Light elements in the Earth’s core. Nat Rev Earth Environ 2, 645–658. https://doi.org/10.1038/s43017-021-00203-6

Hsu, H., Umemoto, K., 2022. Structural transition and re-emergence of iron’s total electron spin in (Mg,Fe)O at ultrahigh pressure. Nat Commun 13, 2780. https://doi.org/10.1038/s41467-022-30100-5

Jackson, I., Rigden, S.M., 1996. Analysis of P-V-T data: constraints on the thermoelastic properties of high-pressure minerals. Physics of the Earth and Planetary Interiors 96, 85–112. https://doi.org/10.1016/0031-9201(96)03143-3

Jang, B.G., He, Y., Shim, J.H., Mao, H., Kim, D.Y., 2023. Oxygen-Driven Enhancement of the Electron Correlation in Hexagonal Iron at Earth’s Inner Core Conditions. J. Phys. Chem. Lett. 14, 3884–3890. https://doi.org/10.1021/acs.jpclett.3c00500

Jiang, J., Zhang, Z., Wen, T., Wentzcovitch, R.M., Sun, Y., 2026. Tetragonal $Fe_2O$: The stable iron oxide at Earth’s core conditions. Phys. Rev. B 113, 054107. https://doi.org/10.1103/j4fd-f7x2

Kelly, J.H., Waxer, L.J., Bagnoud, V., Begishev, I.A., Bromage, J., Kruschwitz, B.E., Kessler, T.J., Loucks, S.J., Maywar, D.N., McCrory, R.L., Meyerhofer, D.D., Morse, S.F.B., Oliver, J.B., Rigatti, A.L., Schmid, A.W., Stoeckl, C., Dalton, S., Folnsbee, L., Guardalben, M.J., Jungquist, R., Puth, J., Shoup, M.J., Weiner, D., Zuegel, J.D., 2006. OMEGA EP: High-energy petawatt capability for the OMEGA laser facility. J. Phys. IV France 133, 75–80. https://doi.org/10.1051/jp4:2006133015

Khandarkhaeva, S., Fedotenko, T., Chariton, S., Bykova, E., Ovsyannikov, S.V., Glazyrin, K., Liermann, H.-P., Prakapenka, V., Dubrovinskaia, N., Dubrovinsky, L., 2022. Structural Diversity of Magnetite and Products of Its Decomposition at Extreme Conditions. Inorg. Chem. 61, 1091–1101. https://doi.org/10.1021/acs.inorgchem.1c03258

Kim, D., Ocampo, I.K., Smith, R.F., Coppari, F., Millot, M., Wicks, J.K., Rygg, J.R., Eggert, J.H., Duffy, T.S., 2023. Ramp Compression of Germanium Dioxide to Extreme Conditions: Phase Transitions in an $SiO_2$ Analog. Phys. Rev. X 13, 031025. https://doi.org/10.1103/PhysRevX.13.031025

Kim, D., Smith, R.F., Ocampo, I.K., Coppari, F., Marshall, M.C., Ginnane, M.K., Wicks, J.K., Tracy, S.J., Millot, M., Lazicki, A., Rygg, J.R., Eggert, J.H., Duffy, T.S., 2022. Structure and density of silicon carbide to 1.5 TPa and implications for extrasolar planets. Nat Commun 13, 2260. https://doi.org/10.1038/s41467-022-29762-y

Kirsch, L.E., Ali, S.J., Fratanduono, D.E., Kraus, R.G., Braun, D.G., Fernandez-Pañella, A., Smith, R.F., McNaney, J.M., Eggert, J.H., 2019. Refractive index of lithium fluoride to 900 gigapascal and implications for dynamic equation of state measurements. Journal of Applied Physics 125, 175901. https://doi.org/10.1063/1.5091722

Kondo, K., Mashimo, T., Sawaoka, A., 1980. Electrical resistivity and phase transformation of hematite under shock compression. J. Geophys. Res. 85, 977–982. https://doi.org/10.1029/JB085iB02p00977

Kresse, G., Hafner, J., 1994. *Ab initio* molecular-dynamics simulation of the liquid-metal–amorphous-semiconductor transition in germanium. Phys. Rev. B 49, 14251–14269. https://doi.org/10.1103/PhysRevB.49.14251

Leonov, I., Rozenberg, G.Kh., Abrikosov, I.A., 2019. Charge disproportionation and site-selective local magnetic moments in the post-perovskite-type $Fe_2O_3$ under ultra-high pressures. npj Comput Mater 5, 90. https://doi.org/10.1038/s41524-019-0225-9

Lister, J.R., Buffett, B.A., 1995. The strength and efficiency of thermal and compositional convection in the geodynamo. Physics of the Earth and Planetary Interiors 91, 17–30. https://doi.org/10.1016/0031-9201(95)03042-U

Liu, J., Sun, Y., Lv, C., Zhang, F., Fu, S., Prakapenka, V.B., Wang, C., Ho, K., Lin, J., Wentzcovitch, R.M., 2023. Iron-rich Fe–O compounds at Earth’s core pressures. The Innovation 4, 100354. https://doi.org/10.1016/j.xinn.2022.100354

Mao, W.L., Shen, G., Prakapenka, V.B., Meng, Y., Campbell, A.J., Heinz, D.L., Shu, J., Hemley, R.J., Mao, H., 2004. Ferromagnesian postperovskite silicates in the D″ layer of the Earth. Proc. Natl. Acad. Sci. U.S.A. 101, 15867–15869. https://doi.org/10.1073/pnas.0407135101

Marsh, S.P., 1980. LASL Shock Hugoniot Data. University of California Press, Berkeley, California.

Maw, J.R., 2004. A Characteristics Code for Analysis of Isentropic Compression Experiments, in: AIP Conference Proceedings. Presented at the SHOCK COMPRESSION OF CONDENSED MATTER - 2003: Proceedings of the Conference of the American Physical Society Topical Group on Shock Compression of Condensed Matter, AIP, Portland, Oregon (USA), pp. 1217–1220. https://doi.org/10.1063/1.1780457

McQueen, R.G., 1989. Shock waves in condensed media: Their properties and the equations of state of materials derived from them. Los Alamos National Lab.(LANL), Los Alamos, NM (United States).

Monkhorst, H.J., Pack, J.D., 1976. Special points for Brillouin-zone integrations. Physical Review B - Condensed Matter and Materials Physics 13, 5188–5192. https://doi.org/10.1103/PhysRevB.16.1748

Murakami, M., Hirose, K., Kawamura, K., Sata, N., Ohishi, Y., 2004. Post-Perovskite Phase Transition in $MgSiO_3$. Science 304, 855–858. https://doi.org/10.1126/science.1095932

Ocampo, I. K., Kim, D., Smith, R. F., Coppari, F., Racioppi, S., Zurek, E., Rygg, J. R., Chin, D. A., Millot, M., Eggert, J. H., and Duffy, T. S., 2026. Data for “Atomic-level structure and pressure-density response of Fe-O compounds at deep Earth and exoplanetary interior conditions” (Version 1) [Dataset]. Mendeley Data. https://doi.org/10.17632/xjs3f4pbs2.1

Ono, S., Ohishi, Y., 2005. In situ X-ray observation of phase transformation in $Fe_2O_3$ at high pressures and high temperatures. Journal of Physics and Chemistry of Solids 66, 1714–1720. https://doi.org/10.1016/j.jpcs.2005.06.010

Perdew, J.P., Burke, K., Ernzerhof, M., 1996a. Generalized Gradient Approximation Made Simple. Physical Review Letters 77, 3865–3868. https://doi.org/10.1103/PhysRevLett.77.3865

Perdew, J.P., Burke, K., Ernzerhof, M., 1996b. [ERRATA] Generalized Gradient Approximation Made Simple. Physical review letters 77, 3865–3868. https://doi.org/10.1103/PhysRevLett.77.3865

Ricolleau, A., Fei, Y., 2016. Equation of state of the high-pressure $Fe_3O_4$ phase and a new structural transition at 70 GPa. American Mineralogist 101, 719–725. https://doi.org/10.2138/am-2016-5409

Rollmann, G., Entel, P., Rohrbach, A., Hafner, J., 2005. High-pressure characteristics of α-Fe2O3 using DFT + U. Phase Transitions 78, 251–258. https://doi.org/10.1080/01411590412331316546

Rothman, S.D., Maw, J., 2006. Characteristics analysis of Isentropic Compression Experiments (ICE). J. Phys. IV France 134, 745–750. https://doi.org/10.1051/jp4:2006134115

Rygg, J.R., Eggert, J.H., Lazicki, A.E., Coppari, F., Hawreliak, J.A., Hicks, D.G., Smith, R.F., Sorce, C.M., Uphaus, T.M., Yaakobi, B., Collins, G.W., 2012. Powder diffraction from solids in the terapascal regime. Review of Scientific Instruments 83, 113904. https://doi.org/10.1063/1.4766464

Rygg, J.R., Smith, R.F., Lazicki, A.E., Braun, D.G., Fratanduono, D.E., Kraus, R.G., McNaney, J.M., Swift, D.C., Wehrenberg, C.E., Coppari, F., Ahmed, M.F., Barrios, M.A., Blobaum, K.J.M., Collins, G.W., Cook, A.L., Di Nicola, P., Dzenitis, E.G., Gonzales, S., Heidl, B.F., Hohenberger, M., House, A., Izumi, N., Kalantar, D.H., Khan, S.F., Kohut, T.R., Kumar, C., Masters, N.D., Polsin, D.N., Regan, S.P., Smith, C.A., Vignes, R.M., Wall, M.A., Ward, J., Wark, J.S., Zobrist, T.L., Arsenlis, A., Eggert, J.H., 2020. X-ray diffraction at the National Ignition Facility. Review of Scientific Instruments 91, 043902. https://doi.org/10.1063/1.5129698

Siebert, J., Badro, J., Antonangeli, D., Ryerson, F.J., 2013. Terrestrial Accretion Under Oxidizing Conditions. Science 339, 1194–1197. https://doi.org/10.1126/science.1227923

Siersch, N.C., Criniti, G., Kurnosov, A., Glazyrin, K., Antonangeli, D., 2023. Thermal equation of state of $Fe_3O_4$ magnetite up to 16 GPa and 1100 K. American Mineralogist 108, 1322–1329. https://doi.org/10.2138/am-2022-8571

Smith, R.F., Fratanduono, D.E., Braun, D.G., Duffy, T.S., Wicks, J.K., Celliers, P.M., Ali, S.J., Fernandez-Pañella, A., Kraus, R.G., Swift, D.C., Collins, G.W., Eggert, J.H., 2018. Equation of state of iron under core conditions of large rocky exoplanets. Nat Astron 2, 452–458. https://doi.org/10.1038/s41550-018-0437-9

Song, X., 1997. Anisotropy of the Earth’s inner core. Reviews of Geophysics 35, 297–313. https://doi.org/10.1029/97RG01285

Syono, Y., Goto, T., Nakagawa, Y., 1977. Phase-transition Pressures of $Fe_3O_4$ and GaAs Determined From Shock-Compression Experiments, in: High-Pressure Research. Elsevier, pp. 463–476. https://doi.org/10.1016/B978-0-12-468750-9.50036-X

Umemoto, K., Wentzcovitch, R.M., Allen, P.B., 2006. Dissociation of $MgSiO_3$ in the Cores of Gas Giants and Terrestrial Exoplanets. Science 311, 983–986. https://doi.org/10.1126/science.1120865

Umemoto, K., Wentzcovitch, R.M., Wu, S., Ji, M., Wang, C.-Z., Ho, K.-M., 2017. Phase transitions in $MgSiO_3$ post-perovskite in super-Earth mantles. Earth and Planetary Science Letters 478, 40–45. https://doi.org/10.1016/j.epsl.2017.08.032

Valencia, D., O’Connell, R.J., Sasselov, D., 2006. Internal structure of massive terrestrial planets. Icarus 181, 545–554. https://doi.org/10.1016/j.icarus.2005.11.021

Van Den Berg, A.P., Yuen, D.A., Umemoto, K., Jacobs, M.H.G., Wentzcovitch, R.M., 2019. Mass-dependent dynamics of terrestrial exoplanets using ab initio mineral properties. Icarus 317, 412–426. https://doi.org/10.1016/j.icarus.2018.08.016

Vogler, T.J., 2009. Determining Material Strengh In Ramp Loading Experiments. AIP Conference Proceedings 1195, 1023–1026. https://doi.org/10.1063/1.3294973

Wagner, F.W., Tosi, N., Sohl, F., Rauer, H., Spohn, T., 2012. Rocky super-Earth interiors: Structure and internal dynamics of CoRoT-7b and Kepler-10b. A&A 541, A103. https://doi.org/10.1051/0004-6361/201118441

Wan, T., Sun, Y., Wentzcovitch, R.M., 2025. Spin state of iron in I-42d-type $Mg_2SiO_4$ at ultrahigh pressures. Phys. Rev. B 111, 245105. https://doi.org/10.1103/PhysRevB.111.245105

Wan, T., Sun, Y., Wentzcovitch, R.M., 2022. Intermediate spin state and the B1 − B2 transition in ferropericlase. Phys. Rev. Research 4, 023078. https://doi.org/10.1103/PhysRevResearch.4.023078

Wang, J., Coppari, F., Smith, R.F., Eggert, J.H., Lazicki, A.E., Fratanduono, D.E., Rygg, J.R., Boehly, T.R., Collins, G.W., Duffy, T.S., 2016. X-ray diffraction of molybdenum under ramp compression to 1 TPa. Phys. Rev. B 94, 104102. https://doi.org/10.1103/PhysRevB.94.104102

Wark, J.S., McMahon, M.I., Eggert, J.H., 2022. Femtosecond diffraction and dynamic high pressure science. Journal of Applied Physics 132, 080902. https://doi.org/10.1063/5.0089388

Waxer, L.J., Maywar, D.N., Kelly, J.H., Kessler, T.J., Kruschwitz, B.E., Loucks, S.J., McCrory, R.L., Meyerhofer, D.D., Morse, S.F.B., Stoeckl, C., Zuegel, J.D., 2005. High-Energy Petawatt Capability for the Omega Laser. Optics & Photonics News 16, 30. https://doi.org/10.1364/OPN.16.7.000030

Weerasinghe, G.L., Pickard, C.J., Needs, R.J., 2015. Computational searches for iron oxides at high pressures. J. Phys.: Condens. Matter 27, 455501. https://doi.org/10.1088/0953-8984/27/45/455501

Wentzcovitch, R.M., Valencia-Cardona, J.J., Zhuang, J., Shukla, G., Sarkar, K., 2023. The Post-Perovskite Transition in Fe- and Al-Bearing Bridgmanite: Effects on Seismic Observables. JGR Solid Earth 128, e2022JB025475. https://doi.org/10.1029/2022JB025475

Wicks, J.K., Smith, R.F., Fratanduono, D.E., Coppari, F., Kraus, R.G., Newman, M.G., Rygg, J.R., Eggert, J.H., Duffy, T.S., 2018. Crystal structure and equation of state of Fe-Si alloys at super-Earth core conditions. Sci. Adv. 4, eaao5864. https://doi.org/10.1126/sciadv.aao5864

Zurkowski, C.C., Yang, J., Chariton, S., Prakapenka, V., Fei, Y., 2026. High Pressure Formation of the Eight-Fold Coordinated Post-Post Spinel $MgFe_2O_4$. Geophysical Research Letters 53, e2025GL120161. https://doi.org/10.1029/2025GL120161

Zurkowski, C.C., Yang, J., Chariton, S., Prakapenka, V.B., Fei, Y., 2022. Synthesis and Stability of an Eight-Coordinated $Fe_3O_4$ High-Pressure Phase: Implications for the Mantle Structure of Super-Earths. JGR Planets 127. https://doi.org/10.1029/2022JE007344

# 7. Tables and Figures

Table 1. Description of target assemblies and stress-density results.

| Material | Experiment # | Facility | Ablator (μm)[a] | Sample (μm)[a] | Window (μm)[a] | X-ray source | Pinhole | Stress (GPa)[b,c] | Density ($g/cm^3$)[b] |
|---|---|---|---|---|---|---|---|---|---|
| $Fe_2O_3$ | s34585 | EP | SCD[37] | Fe2O3[11] | LiF[92] | Fe | Pt | 175(6) | 8.34(19) |
| | s35007 | EP | SCD [40] | Fe2O3[13] | LiF[93] | Fe | Ta | 211(6) | 8.76(14) |
| | s106955 | 60 | SCD [41] | Fe2O3[12] | LiF[99.5] | Fe | Ta | 256(5) | 9.34(5) |
| | s35016 | EP | SCD [42] | Fe2O3[10] | LiF[97.5] | Fe | Ta | 264(7) | 9.44(13) |
| | s106953 | 60 | SCD [37] | Fe2O3[15] | LiF[104.5] | Fe | W | 351(12) | 10.02(12) |
| | s38768 | EP | SCD[16]Au[1]SCD [17] | Fe2O3[12] | SCD[106] | Fe | Ta | 468(14) | - |
| | s106964 | 60 | SC [15]Au[1] SCD [16.5] | Fe2O3[12] | SCD[60] | Fe | Ta | 557(16) | - |
| | s106959 | 60 | SC [15]Au[1]SCD [17] | Fe2O3[15] | SCD[60] | Fe | Ta | 721(21) | - |
| $Fe_3O_4$ | s35011 | EP | SCD [43] | Fe3O4[13] | LiF[102] | Fe | Ta | 248(7) | 9.58(26) |
| | s38771 | EP | SCD [39] | Fe3O4[11] | LiF[100] | Fe | Pt | 343(9) | 10.44(4) |
| | s106954 | 60 | SCD [39] | Fe3O4[12] | LiF[96.5] | Ge | Pt | 350(9) | 10.39(34) |
| | s106952 | 60 | SCD [39] | Fe3O4[12] | LiF[98] | Cu | Ta | 370(15) | 10.62(9) |
| | s106958 | 60 | SCD [40] | Fe3O4[12] | LiF[98] | Ge | Pt | 410(10) | 10.71(25) |
| | s38770 | EP | SCD[16.5]Au[1] SCD [16] | Fe3O4[13] | SCD[103] | Fe | Pt | 477(11) | 11.43(49) |

[a]Numbers in brackets are target thicknesses in micron.

[b]Numbers in parentheses represent one standard deviation uncertainty in last digit(s).

[c]Experiment s38770 has an additional +50 GPa systematic uncertainty due to the uncertainty in the strength of diamond upon pressure release (Wicks et al., 2018).

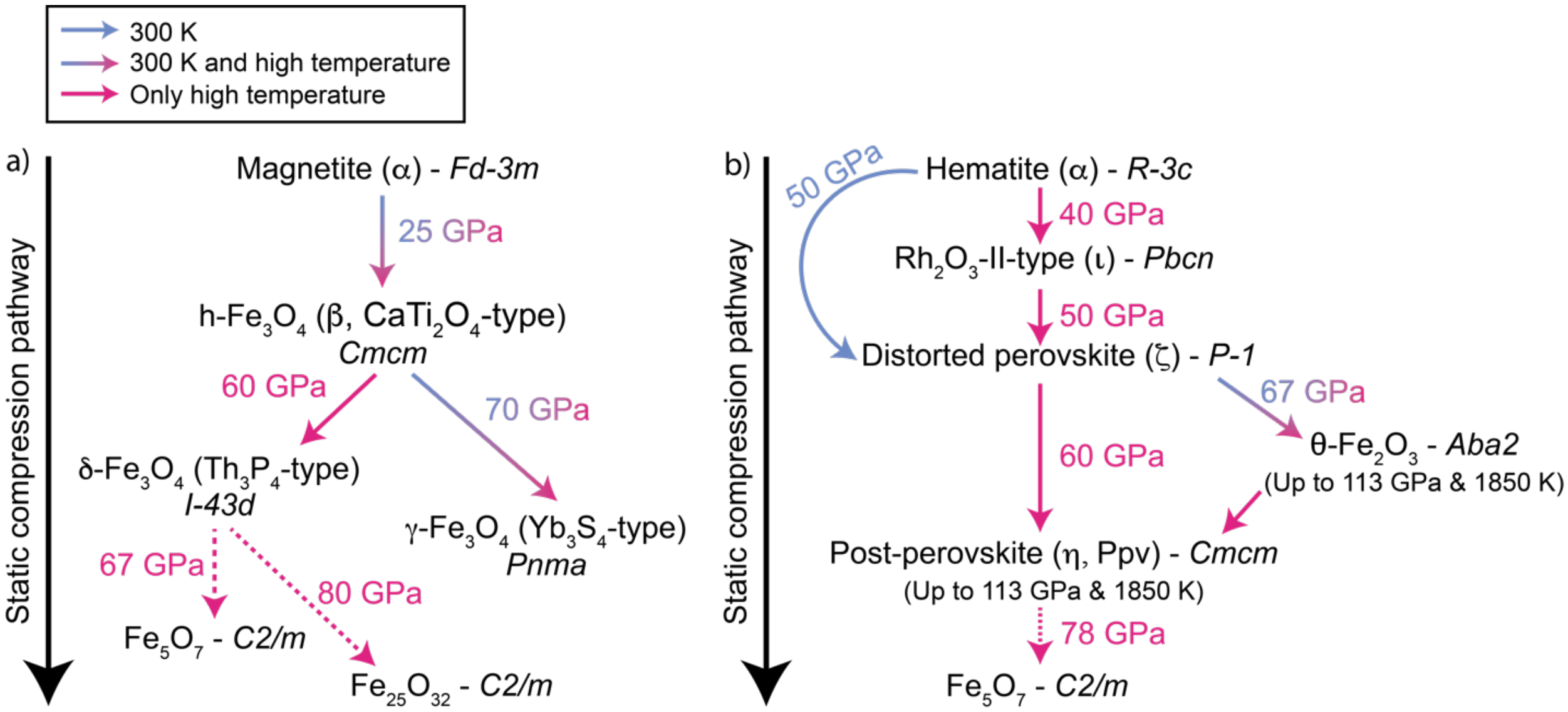

Figure 1. Summary of the high-pressure polymorphs (from static high-pressure experiment) of $Fe_3O_4$ (Fei et al., 1999; Khandarkhaeva et al., 2022; Ricolleau and Fei, 2016; Zurkowski et al., 2022) and $Fe_2O_3$ (Bykova et al., 2016). Transition pressures shown are averages of reported values. Arrows indicate transitions that are observed at 300-K (blue), at 300-K and up to ~1600 K (mixed blue-magenta), and under high temperature conditions (>1600 K, magenta). Dashed lines show the pressures at which partial dissociation of $Fe_3O_4$ and $Fe_2O_3$ at high temperatures occurs.

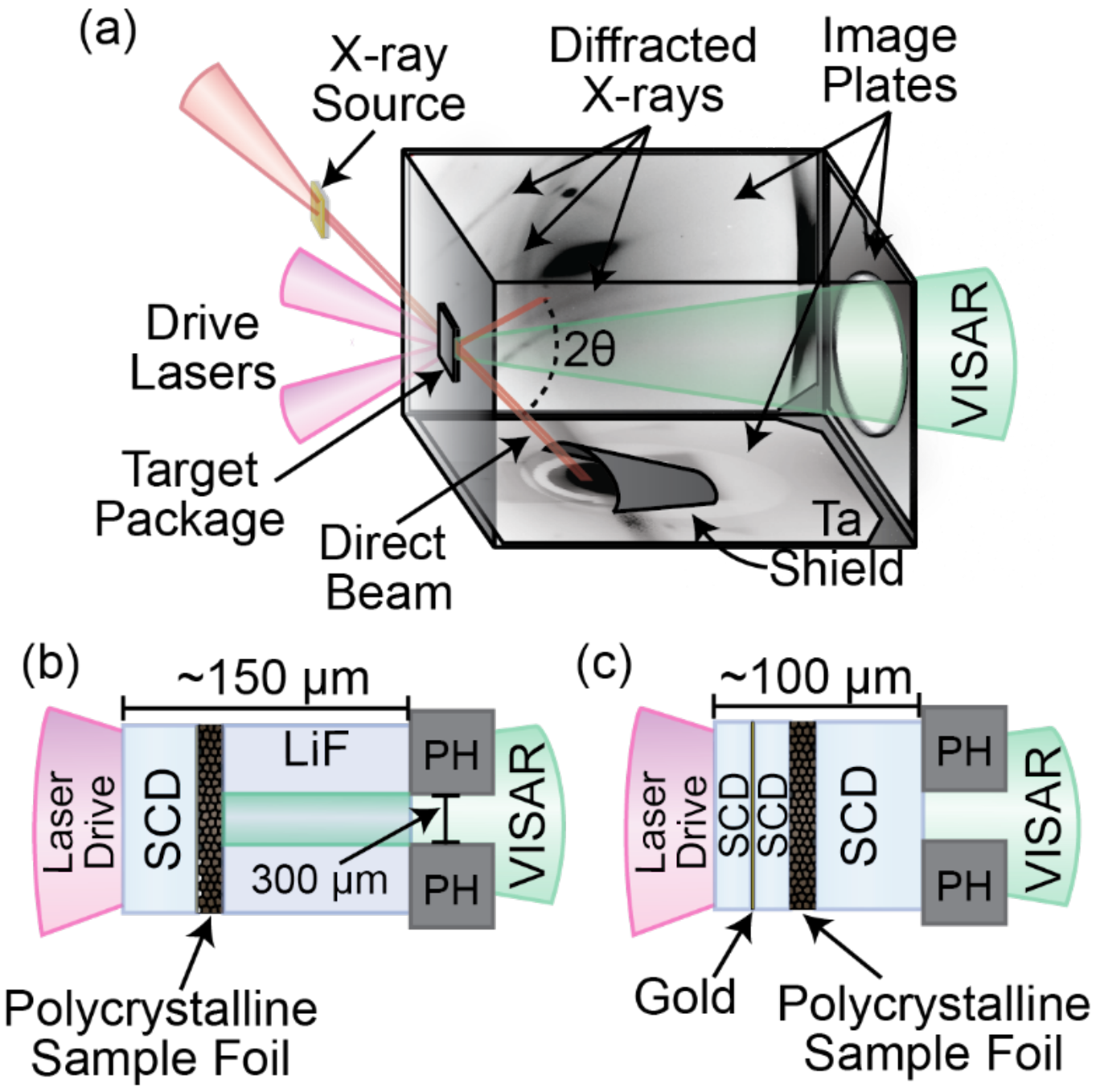

Figure 2. a) Experimental configuration showing the target, X-ray source, and diagnostics. The target is mounted on the front of an enclosure that is lined with image plates that record x-ray diffraction from the sample. Velocity is monitored using a line-VISAR system with a 532-nm laser focused onto the back of the target through the aperture in the enclosure and the 300-μm diameter pinhole (PH). b) Side view of low-pressure target packages (not to scale). c) Side view of high-pressure target packages (not to scale). Drive laser focus spot sizes were 1100 and 800 μm for experiments performed and OMEGA EP and OMEGA 60, respectively.

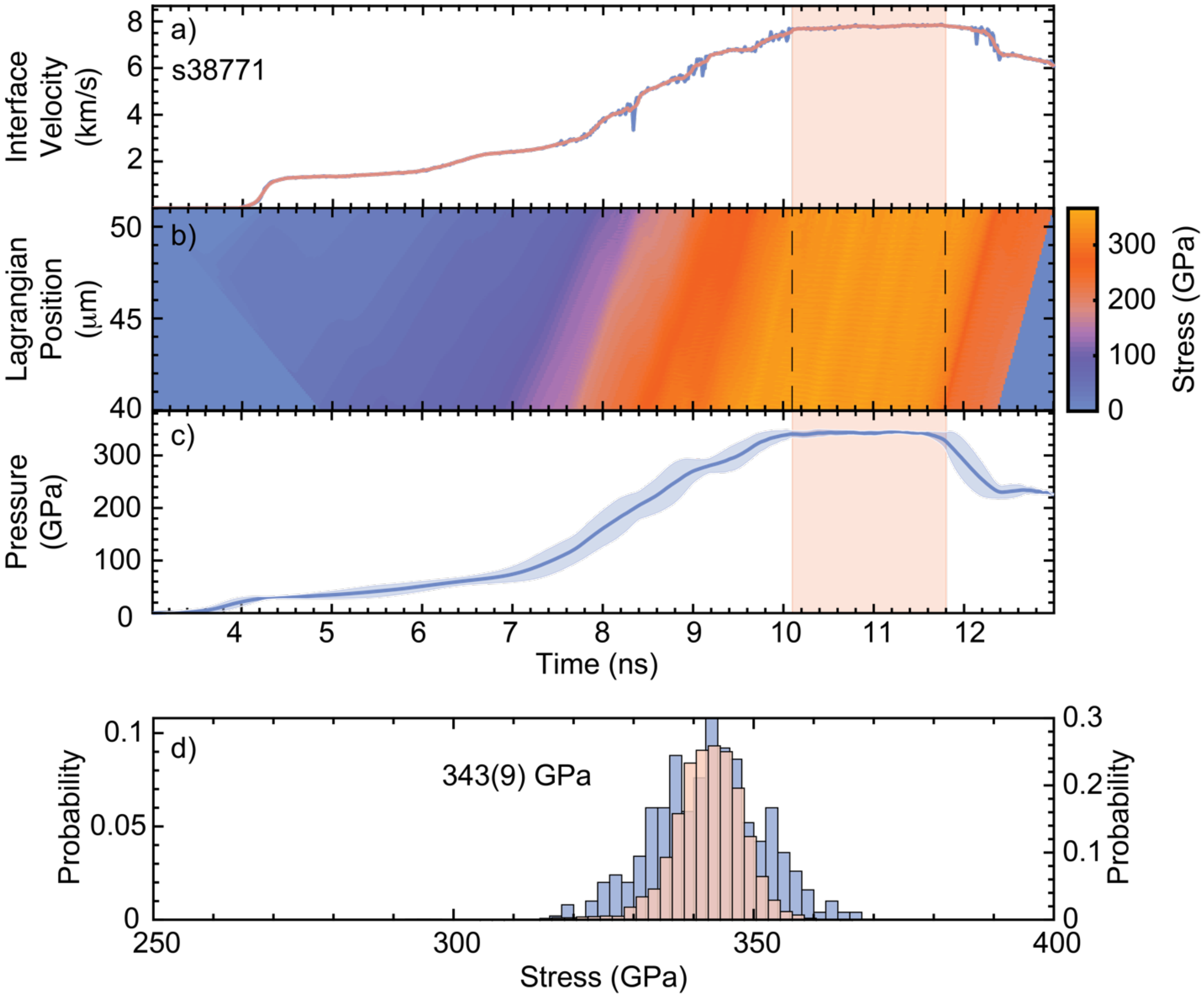

Figure 3. Determination of stress for LiF-windowed target using the method of characteristics. a) Refractive index corrected sample/LiF interface particle velocity shown in blue. As sharp features in the velocity profile are due to noise (e.g., speckle), a 10-point moving average is used to smooth the velocity profile (orange line). The 1.7-ns x-ray probe time is shown by the orange vertical band. b) A Lagrangian position-time-stress map within the ramp-compressed $Fe_3O_4$ sample from a single characteristics calculation and c) the stress-time profile within the sample for that calculation. The solid blue line shows the spatial median in stress, where the shaded blue region shows the one standard deviation representing the spatial stress gradient. d) The distribution of stress states from the single back-propagating characteristics calculation is shown in orange (right axis) and the distribution of median stress states from the Monte Carlo ensemble (left axis), reflecting the random uncertainty, is shown in blue.

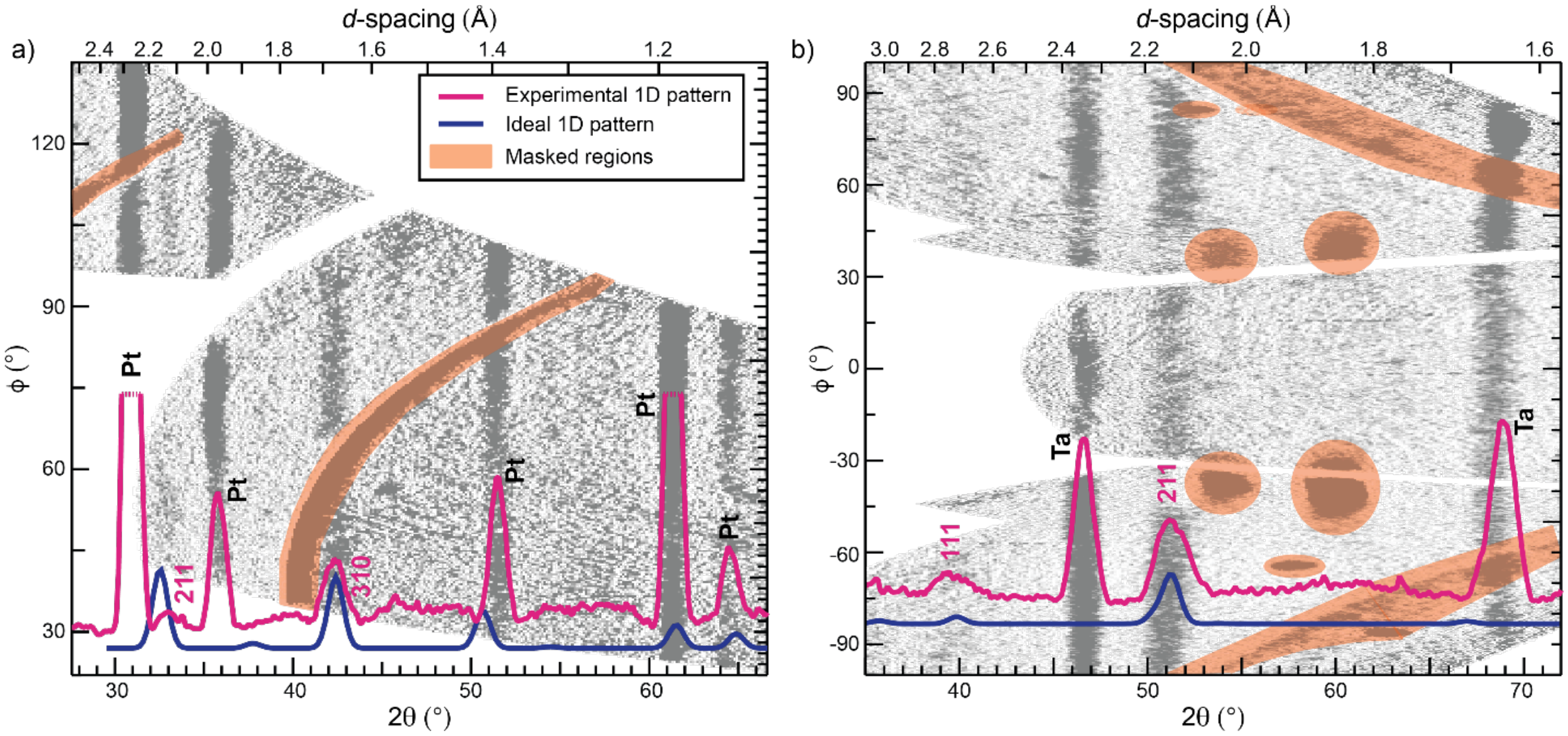

Figure 4. Representative 2-D diffraction images from a) $Fe_3O_4$ at 350(9) GPa and b) $Fe_2O_3$ at 264(7) GPa. Integrated 1-d patterns are shown in magenta. Ideal diffraction patterns calculated for the $Th_3P_4$-type $Fe_3O_4$ and $\theta$-$Fe_2O_3$ structures (assuming hydrostatic pressure and a perfect randomly oriented powder) are shown in blue. Orange regions (single crystal spots, fluorescence features, etc.) are masked and not included in the integration. Reference pinhole (Pt and Ta, black) and indexed sample diffraction peaks (magenta) labeled above the experimental diffractogram.

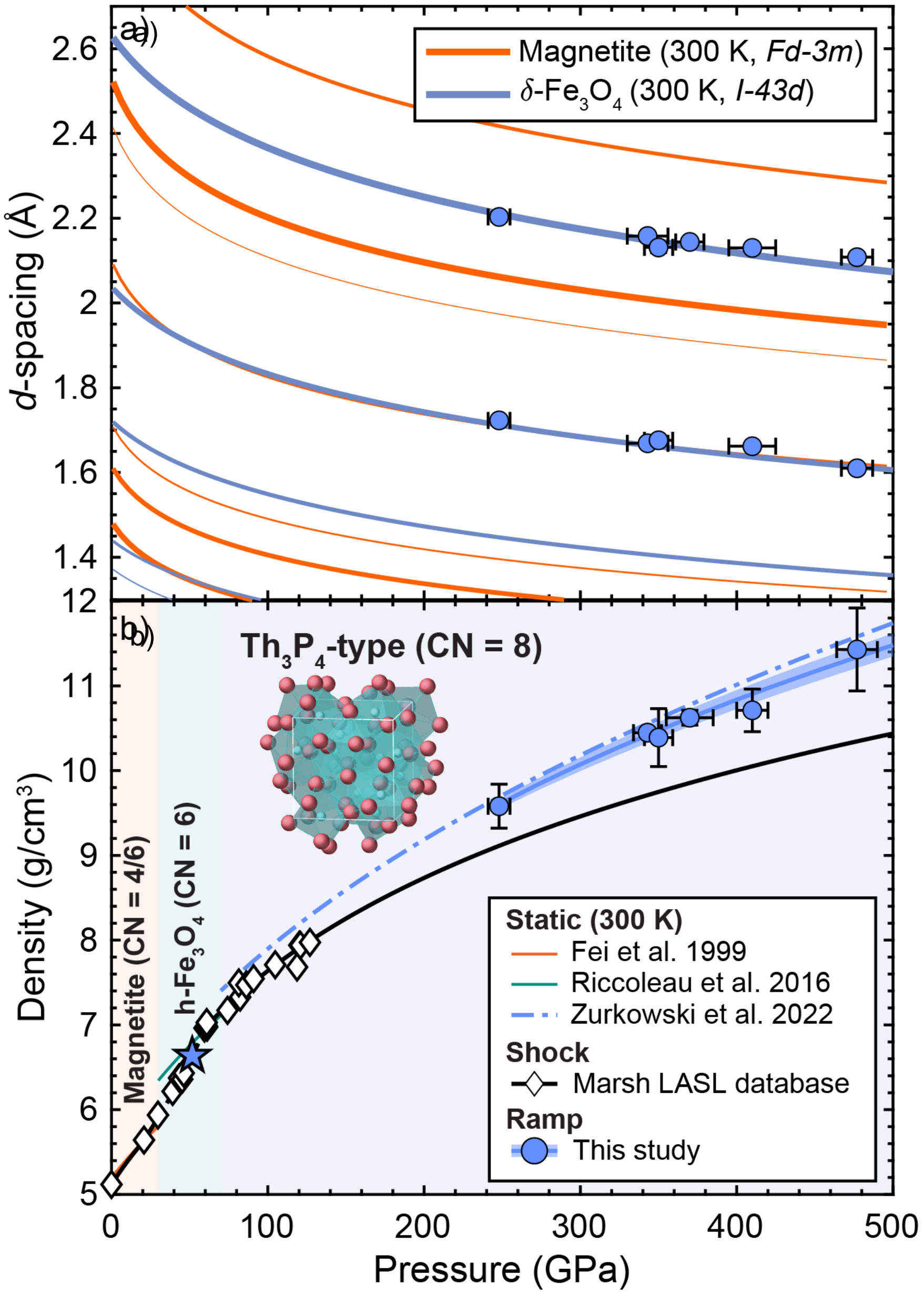

Figure 5. (a) *d*-spacings as a function of pressure (300-K EOS extrapolations) or longitudinal stress (our experimental results) for magnetite-type $Fe_3O_4$ (orange) and the high-pressure $Th_3P_4$-type phase (blue). The thickness of the line shows the expected relative reflection intensity. Our observed *d*-spacings are shown in blue markers. Uncertainties are smaller than the marker. (b) 300-K static pressure-density data for magnetite (Fei et al., 1999), h-$Fe_3O_4$ ($CaTi_2O_4$-type)(Ricolleau and Fei, 2016), and the $Th_3P_4$-type phase(Zurkowski et al., 2022) are shown with the solid orange, green and dashed blue lines. Hugoniot stress-density data on 1% porous $Fe_3O_4$(Marsh, 1980) shown in the white diamond markers and the corresponding Hugoniot is shown in black. The density at the initial ~50 GPa shock is indicated by the blue star. Densities determined from *in situ* x-ray diffraction in this study are shown in the blue markers. Error bars reflect the extent of anisotropic lattice strain on the high-pressure phase. A second-order Birch-Murnaghan (BM2) fit to our ramp compression data, and the uncertainties in the fit, are shown in by the solid blue line and shaded band, respectively. The BM2 fit parameters are shown in Table S4.

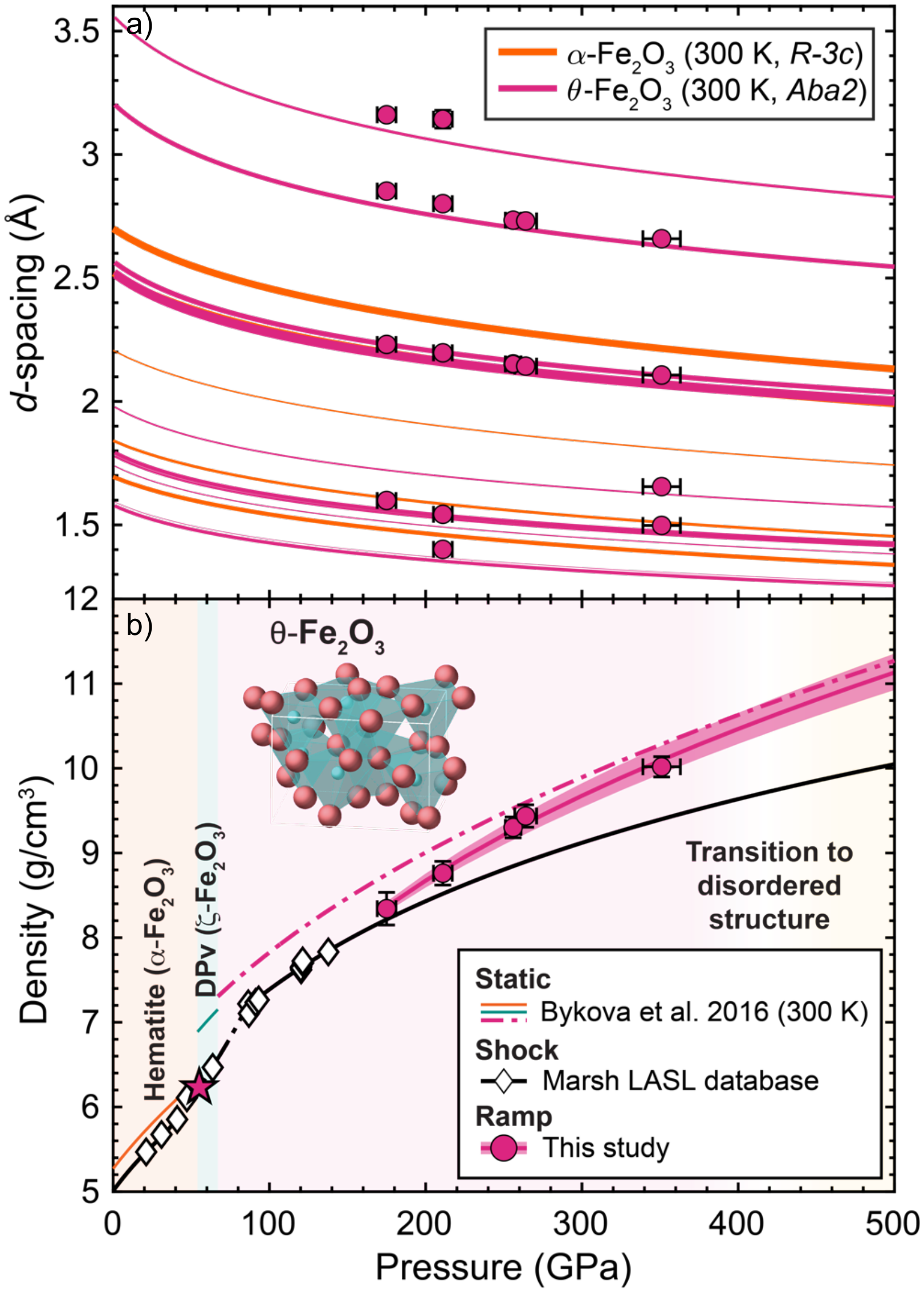

Figure 6. a) *d*-spacings as a function of pressure for $\alpha$-$Fe_2O_3$ (orange) and the high-pressure $\theta$-$Fe_2O_3$ phase (magenta). The thickness of the line shows the expected relative diffraction intensity. *d*-spacings from this study, corresponding to longitudinal stress states are shown in magenta markers. In most cases, uncertainties in *d*-spacing are smaller than the marker. b) Room temperature pressure-density relations for hematite, the distorted perovskite-type phase, and the $\theta$-type post-perovskite structure from(Bykova et al., 2016). The Hugoniot stress-density results from(Marsh, 1980) are shown in the white diamond markers and linear fits to the elastic, mixed, and high-pressure phases are shown by the black curves. Densities determined from *in situ* x-ray diffraction in this study are shown in the magenta markers. Between 351(12) and 468(14) GPa, we observe a loss of diffraction lines, which indicate transformation to a disordered structure. We fit our ramp compression data to a BM2 EOS form, the results of which are shown by the solid magenta line (shaded region shows the uncertainty in the fit) and in Table S4. The density at the initial ~50 GPa shock is indicated by the magenta star.

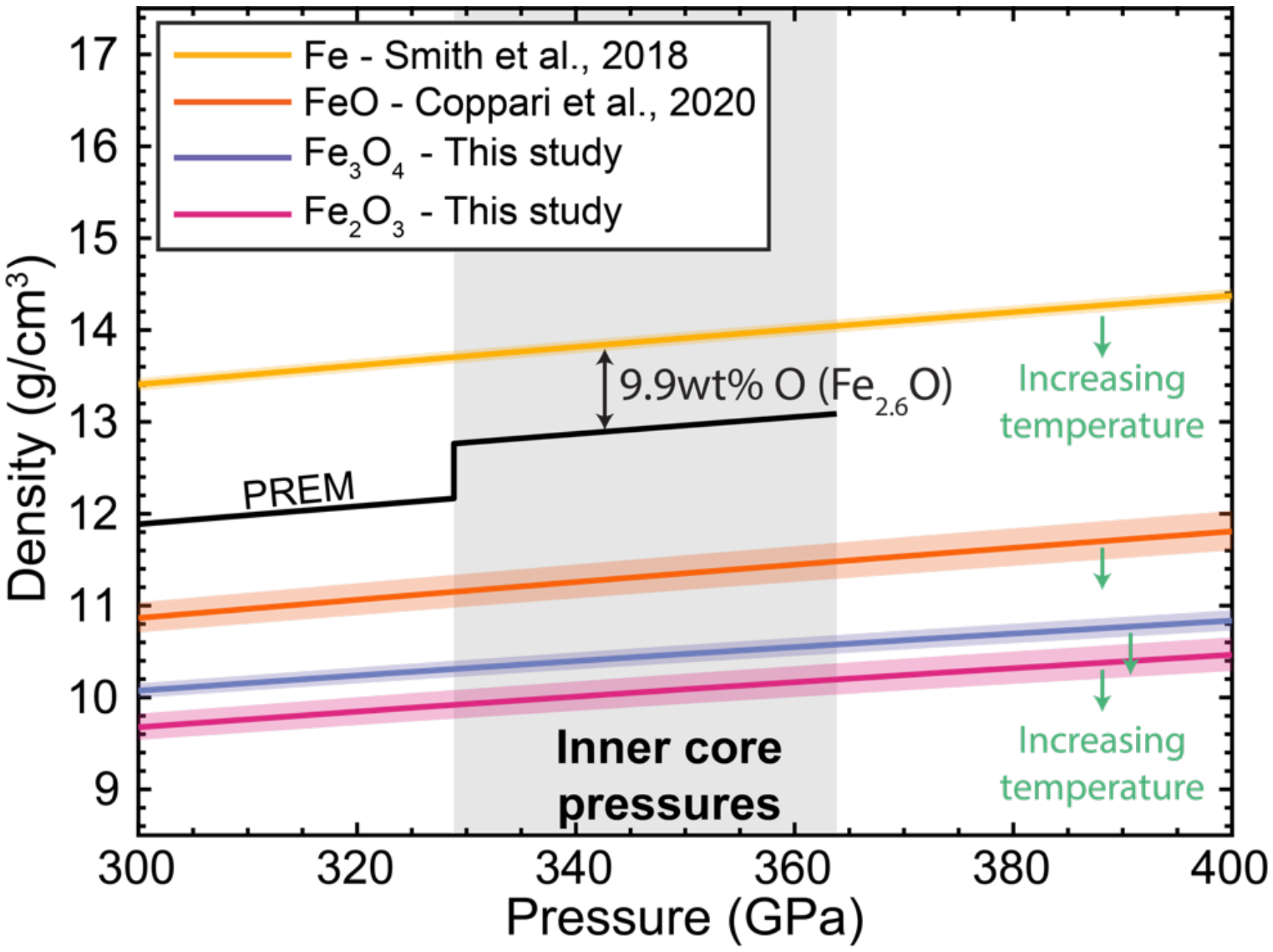

Figure 7. a) Pressure-densities for Fe (Smith et al., 2018), $Fe_{0.94}O$ (Coppari et al., 2021), $Fe_3O_4$, and $Fe_2O_3$ along their ramp compression P-T pathways. The 1-D PREM model for the density structure of Earth is shown by the solid black line. The gray band shows the pressure range of the Earth’s inner core. Green arrows indicate the expected density decrease due to elevated temperatures of the inner core relative to the ramp compression pressure-temperature path.